\documentclass[a4paper]{article}
\usepackage{graphicx} 
\usepackage{amsmath,amssymb,amsthm}
\usepackage{enumerate}
\usepackage[svgnames]{xcolor}
\usepackage{color}
\usepackage{hyperref}
\hypersetup{
    colorlinks=true,
    linkcolor=purple,
    citecolor=blue,
    urlcolor=Navy,
    filecolor=Gray,
}
\usepackage{cleveref}
\usepackage{graphicx}
\usepackage{tikz}
\usepackage{tcolorbox}
\usepackage{authblk}
\usepackage{thmtools}
\usepackage{thm-restate}
\usepackage{geometry}
\usepackage{fontawesome5}
\usepackage{orcidlink}
\usepackage{geometry}
\newtheorem{lemma}{Lemma}
\newtheorem{claim}{Claim}

\newtheorem{observation}{Observation}
\newtheorem{proposition}{Proposition}

\newenvironment{claimproof}{\let\oldqedsymbol\qedsymbol\renewcommand{\qedsymbol}{$\lhd$}\begin{proof}}{\end{proof}\let\qedsymbol\oldqedsymbol}

\title{On Finding a Maximum Matching with Positive Disjunctive Constraints - A Parameterized Perspective}

\author[1]{Arpit Kumar\thanks{arpitk@iiitd.ac.in \href{mailto:arpitk@iiitd.ac.in}{\textcolor{purple}{\faEnvelope}} \href{https://sites.google.com/iiitd.ac.in/arpit-gang}{\faHome} \orcidlink{0009-0002-0741-5682}}}

\author[1]{Diptapriyo Majumdar\thanks{diptapriyo@iiitd.ac.in \href{mailto:diptapriyo@iiitd.ac.in}{\textcolor{purple}{\faEnvelope}} \href{https://diptapriyomajumdar.wixsite.com/toto}{\faHome} \orcidlink{0000-0003-2677-4648}}}

\author[2]{Shivdutt Sharma\thanks{shiv@iiitu.ac.in \href{mailto:shiv@iiitu.ac.in}{\textcolor{purple}{\faEnvelope}} \href{https://sites.google.com/iiitu.ac.in/shivdutt-sharma/bio}{\faHome}}}

\affil[1]{Indraprastha Institute of Information Technology Delhi, India}
\affil[2]{Indian Institute of Information Technology Una, India}

\date{}

\crefname{reductionrule}{reduction rule}{reduction rules}
\Crefname{reductionrule}{Reduction Rule}{Reduction Rules}
\crefrangeformat{reductionrule}{Reduction Rules~#3#1#4--#5#2#6}

\crefname{claim}{claim}{claims}
\Crefname{claim}{Claim}{Claims}
\crefrangeformat{claim}{Claims~#3#1#4--#5#2#6}

\crefname{branchingrule}{branching rule}{branching rules}
\Crefname{branchingrule}{Branching Rule}{Branching Rules}
\crefrangeformat{reductionrule}{Reduction Rules~#3#1#4--#5#2#6}

\usepackage{todonotes}

\usepackage{booktabs}
\usepackage{multirow}
\usepackage{array}

\newcommand{\defparproblem}[4]{%
  \vspace{3mm}%
  \noindent\fbox{%
    \begin{minipage}{0.975\textwidth}%
      \noindent\textsc{#1}\par%
      \noindent\textbf{Input:} #2\par%
      \noindent\textbf{Parameter:}~#3\par%
      \noindent\textbf{Question:} #4%
    \end{minipage}%
  }%
  \vspace{2mm}%
}
\newcommand{\defdecproblem}[3]{%
  \vspace{3mm}%
  \noindent\fbox{%
    \begin{minipage}{0.975\textwidth}%
      \noindent{#1}\par%
      \noindent\textbf{Input:} #2\par%
      \noindent\textbf{Question:} #3%
    \end{minipage}%
  }%
  \vspace{2mm}%
}

\newcommand{\wmmfg}{{\sc Weighted Maximum Matching with Forcing Graph}}
\newcommand{\mmfg}{{\sc Maximum Matching with Forcing Graph}}
\newcommand{\MMFG}{\textsf{MMFG}}
\newcommand{\WMMFG}{\textsf{W-MMFG}}
\newcommand{\VC}{{\sc Vertex Cover}}

\newcommand{\cOO}{{\mathcal O}}
\newcommand{\yesinst}{{\sf yes}-instance}
\newcommand{\noinst}{{\sf no}-instance}

\newcommand{\twosat}{{\sc 2-SAT-3UB}}
\newcommand{\true}{{\sf true}}
\newcommand{\false}{{\sf false}}
\newcommand{\nphard}{{\sf NP-hard}}
\newcommand{\whard}{{\sf W[1]-hard}}
\newcommand{\wcomplete}{{\sf W[1]-Complete}}
\newcommand{\apxhard}{{\sf APX-hard}}
\newcommand{\sat}{{\sf SAT}}
\newcommand{\cnf}{{\sf CNF}}
\newcommand{\poly}{\operatorname{poly}}
\newcommand{\diss}{{\sf diss}}
\newcommand{\vc}{{\sf vc}}
\newcommand{\coc}{{\sf coc}}
\newcommand{\mis}{{\sc Multicolored Independent Set}}
\newcommand{\MIS}{{\sf MIS}}
\newcommand{\tw}{\operatorname{tw}}
\newcommand{\ie}{i.e.,}

\begin{document}

\maketitle

\begin{abstract}
    In \wmmfg\ (\WMMFG), given a primary graph $G$, a forcing graph $H$ such that $V(H)= E(G)$, a weight function $w:E(G)\to \mathbb{Q}_{\ge 1}$ and an integer $k$, the goal is to determine whether there exists a matching $M\subseteq E(G)$ with $w(M)\ge k$ such that $M$ is a vertex cover of $H$.
    We also study the unweighted version of \WMMFG, called \mmfg\ (\MMFG).
    While \WMMFG\ is known to be \nphard\ by Darmann et al. [DAM-11], whether `\MMFG\ is \nphard' is an open question.
    First, we address that \MMFG\ is \nphard\ even when $G$ and $H$ are acyclic with at most 4 vertices in each component.
    Interestingly, we also provide a polynomial time algorithm whether a feasible solution for \WMMFG\ exists by removing the constraint of the solution size.
    Then, we provide a parameterized perspective for both the problems where we study the problems with respect to different structural parameters.
    We draw a clear line between {\sf FPT} and {\sf W-hardness} of the problems.
    \WMMFG, parameterized by both the solution size $k$ and $\vc(H)$, is {\sf FPT} while \MMFG, parameterized by $\diss(G)$, is \wcomplete.
    Finally, we provide a very first polynomial kernel of \WMMFG, when parameterized by $k$ with the encoding size $\cOO(k^8)$ of the instance, and $\cOO(k^2)$ vertices and edges. 
\end{abstract}

\section{Introduction}\label{sec:intro}
Nowadays, it has become a trend to introduce some additional constraints to a polynomial time solvable combinatorial optimization problems like {\sc Min Cut, Minimum Spanning Tree, Shortest Path} etc.
The motivation behind on introducing these additional constraint is because they are easily applicable in the real-world setting.
One of these several additional constraints is {\em binary disjunctive constraints}~\cite{darmann_paths_2011}.
Given a pair of two adjacent vertices in a graph, a {\em positive disjunctive constraint} enforces that at least one of them is in a feasible solution while a {\em negative disjunctive constraint} enforces that at most one of them is in a feasible solution.
Such graphs are called {\em constraint graphs}: {\em conflict graphs} if there are negative disjunctive constraints on each pair of vertices; and {\em forcing graph}. 
Note that a feasible solution is an independent set in the conflict graph while a vertex cover in the forcing graph.
In the literature, the problems with conflict graph has been explored thoroughly,\ie\ {\sc conflict-free}-$\Pi$ problems where $\Pi$ is a combinatorial optimization problem solvable in polynomial time.
However, the problem with forcing graph are underexplored.
To the best of our knowledge, a parameterized perspective of Shortest Path with forcing graph has been provided in a recent study~\cite{BandopadhyayBMP26} and no other problem has been explored in this setting.

Formally, an input to the {\sf Forcing-Version} of a classical combinatorial optimization problem $\Pi$, called as {\sf Forcing-Version} $\Pi$ consists of an instance $I$ of $\Pi$ along with a forcing graph $H$,\ie\ $(I, H)$.
The vertex set of the forcing graph is the edge set of the primary graph.
A solution of Forcing-Version $\Pi$ for the instance $(I, H)$ is a solution of $I$ for the original problem, along with the property that the solution forms a vertex cover for $H$.
In this study, we provide a parameterized perspective of {\sc Maximum Matching with Forcing Graph}.
To make the study self-sufficient, we study the following two versions of the problem:

\defdecproblem{{\wmmfg} (\WMMFG)}{A primary graph $G=(V, E)$, a weight function $w: E \to \mathbb{Q}_{\ge 1}$,  a forcing graph $H$ such that $V(H)=E(G)$ and an integer $k$.}{Is there a matching $M$ in $G$ such that $w(M) \geq k$ and $M$ forms a vertex cover in $H$?}

\defdecproblem{\mmfg\ (\MMFG)}{A primary graph $G=(V, E)$, a forcing graph $H$ such that $V(H)=E(G)$ and an integer $k$.}{Does there exist a matching $M$ in $G$ of size at least $k$ such that $M$ forms a vertex cover in $H$?}

Note that \WMMFG\ becomes \MMFG\ if we set $w:E(G)\to \{1\}$. 

\vspace{-8pt}
\subparagraph*{Our Contribution.}
In this paper, we initiate the parameterized study of \wmmfg\ and \mmfg.
\WMMFG\ is known to be \nphard\ by~\cite{darmann_paths_2011} while the status of \nphard ness of \MMFG\ is unknown. 
We first show that \MMFG\ is \nphard.
Moreover, we provide a polynomial time algorithm for \WMMFG\ if we remove the constraint of the weight of a feasible solution at least $k$. 
Then, we study both problems under parameterized complexity where we explore FPT status of the problems with respect to some distinct structural parameters including the solution size.
We provide a following list of our results and \Cref{table:results-summary}:
\begin{table}[b]
    \centering
    \begin{tabular}{l|c|c|c}
        \toprule
        \textbf{\WMMFG/\MMFG} & \textbf{Parameter} & \textbf{Our Result} & \textbf{Reference}\\
        \midrule
        \WMMFG\ (feasibility testing) &  & {\sf P} & \Cref{lem:sat-to-matching}\\
        \MMFG\ &  & \nphard\ & \Cref{nphardness}\\
        \MMFG\ & $\diss(G)$ & \wcomplete\ & \Cref{w-complete}\\
        \WMMFG\ & $\vc(H)$ & {\sf FPT} & \Cref{w-fpt-vc-H}\\
        \WMMFG\ & $k$ & {\sf FPT} & \Cref{w-fpt-k}\\
        \WMMFG & $k$ & $\cOO(k^8)$ {\sf Kernel} & \Cref{poly-kernel-k}\\
        \hline
    \end{tabular}
    \caption{Summary of Our Results.
    \WMMFG\ is known to be \nphard~\cite{darmann_paths_2011}. 
    \Cref{nphardness} implies that \MMFG\ is {\sf para-NP-Hard} with respect to the parameter 4-$\coc(G)$. 
    If \WMMFG, parameterized by $p$, is {\sf FPT} then \MMFG, parameterized by $p$, is FPT. 
    Moreover, If \MMFG, parameterized by $p$, \whard\ then \WMMFG, parameterized by $p$, is \whard.
    Note that $k\le \vc(G)$ with respect to \WMMFG\ and \MMFG.}
    \label{table:results-summary}
\end{table}
\begin{restatable}{theorem}{MmfgNPhardness}
    \label{nphardness}
    \mmfg\ is \nphard\ when both the primary graph and the forcing graph is acyclic, and every component of the primary graph and the forcing graph has at most 4 and 3 vertices respectively.
\end{restatable}
\begin{restatable}{theorem}{MmfgDissGWComplete}
    \label{w-complete}
    \mmfg, parameterized by the dissociation number of the primary graph, W[1]-complete.
\end{restatable}
\begin{restatable}{theorem}{WMmfgFPTVC}
    \label{w-fpt-vc-H}
    \wmmfg\ is fixed parameter tractable with respect to the vertex cover number of forcing graph as a parameter and can be solved in $\cOO^{*}(2^{{\vc}(H)})$.
\end{restatable}
\begin{restatable}{theorem}{WMmfgFPTk}
    \label{w-fpt-k}
    \wmmfg\ is fixed parameter tractable with respect to the solution size as a parameter and can be solved in $\cOO^{*}(2^k)$.
\end{restatable}
\begin{restatable}{theorem}{MmfgPolyK}
    \label{poly-kernel-k}
    \wmmfg, parameterized by the solution size $k$, admits a polynomial kernel with $\cOO(k^2)$ vertices and edges, and the total encoding size of the reduced instance is $\cOO(k^8)$ bits. 
\end{restatable}
\subparagraph*{Related Work.}
Darmann et al.~\cite{darmann_paths_2011} initiated the study of polynomial time solvable combinatorial problems with disjunctive binary constraints (DBC).
As we discussed earlier, positive disjunctive constraint lead to forcing variant of the problem while negative disjunctive constraint leads to conflict-free variants of a problem.
Related work is very rich in the context of Conflict-free variant of problems like {\sc Bin Packing}~\cite{EpsteinFL11,GendreauLS04,jansen1999approximation}, {\sc Knapsack}~\cite{PferschyS09}, {\sc Minimum Spanning Tree}~\cite{DarmannPS09,darmann_paths_2011}, {\sc Set Cover}~\cite{even2009scheduling}, {\sc Shortest Path}~\cite{AgrawalJKS20,darmann_paths_2011}, {\sc Cut}~\cite{KalyanasundaramK26,RauchRS25}, {\sc Matching}~\cite{AgrawalJKS20}.
However, there are a few problems have been explored with DBC such as {\sc Maximum Flow}~\cite{PferschyS13}, {\sc Knapsack}~\cite{PferschyS17}, {\sc Maximum Acyclic Subgraph}~\cite{MapaU15}.
Note that most of them are NP-hard even when the classical version is polynomial-time solvable.
A parameterized perspective of a few among these problems have been provided as well in the literature~\cite{AgrawalJKS20,BandopadhyayBMP26,jain2020conflict}. 
For the {\sc Shortest Path with Forcing Graph} problem parameterized by the solution size $k$, Bandopadhyay et al.~\cite{BandopadhyayBMP26} presented an $\cOO^*(2^k)$-time {\sf FPT} algorithm and a polynomial kernel of $\cOO(k^5)$ vertices on arbitrary primary graphs $G$ and forcing graphs $G_f$.
They also showed that the problem becomes polynomial-time solvable when $G_f$ is $2K_2$-free, and improved the kernel size to $\cOO(k^3)$ vertices in three restricted settings: when $G$ is planar, when $G_f$ is a cluster graph, or when $G_f$ has bounded degree.
Finally, for the {\sc SPFG-$\mathcal{G}$-Deletion} variant, which is NP-hard even on sparse graphs when $G_f$ is a collection of disjoint edges (following Darmann et al.~\cite{darmann_paths_2011}), they designed an FPT algorithm when $\mathcal{G}$ is the class of $2K_2$-free graphs.

\section{Preliminaries and Some Results}\label{sec:prelim}
\subparagraph*{Sets, Numbers, and Graph Theory.}
Throughout the paper, all the graphs considered are simple, finite, and undirected graph.
A {\em matching} $M\subseteq E(G)$ in a graph $G$ if $e\cap f = \emptyset$ for all distinct $e, f\in M$.
Here, $e\cap f = \emptyset$ is referred as $e$ and $f$ do not share any endpoint.
The vertices in $V(M)$ are called {\em matched vertices} by $M$ while the vertices in $V(G)\setminus V(M)$ are called {\em unmatched vertices} by $M$.
A {\em dissociation set} $D\subseteq V(G)$ is called a  if $\Delta(G-D)\le 1$, \ie\ each connected component of the graph $G-D$ has at most 2 vertices.
A {\em vertex cover} of a graph $G$ is a subset $S\subseteq V(G)$ such that each edge in $G$ is incident to at least one vertex in $S$.
A subset $I\subseteq E(G)$ is called an {\em independent set} if the vertices in $I$ are pairwise non-adjacent.
Moreover, $\diss(G)=\min\{|D|: D\subseteq V(G), \Delta(G-D)\leq 1\}$, $\vc(G)=\min\{|S|: S\subseteq V(G), e\cap S\neq\emptyset\ \forall e\in E(G)\}$.
Here, $e\cap S\neq\emptyset$ means that $e$ has an endpoint in $S$.
Let $M\subseteq E(G)$ be a matching in $G$ and a weight function $w:E(G)\to \mathbb{Q}_{\ge 1}$.
An edge $e\in E(G)$ is called {$M$-free} if $e\cap V(M)= \emptyset$. 
And, $w(M) = \sum\limits_{e\in M}w(e)$. 

\begin{proposition}[Theorem 3.3~\cite{FrankT87}]
    \label{prop:frank-tardos}
    There is an algorithm that, given a vector $w \in \mathbb{Q}^r$ and an integer $N$, in polynomial time finds a vector $\bar{w} \in \mathbb{Z}^r$  with $\|\bar{w}\|_{\infty}\le 2^{4r^3}N^{r(r+2)}$ such that $\operatorname{sign}(w^\top b)=\operatorname{sign}(\bar{w}^\top b)$ for all vectors $b \in \mathbb{Z}^r $ with $\|b\|_1\leq N-1$.
\end{proposition}

\begin{proposition}[Corollary 2~\cite{EtscheidKMR17}]
    \label{prop:bounding-vector-size}
    There is an algorithm that, given a vector $w \in \mathbb{Q}^r$ and a rational $W \in \mathbb{Q}$, in polynomial time finds a vector $\overline{w}\in \mathbb{Z}^r$ with  $\|w\|_{\infty} = 2^{\cOO(r^3)}$ and an integer $\overline{W} \in \mathbb{Z}$ with total encoding length $\cOO(r^4)$, such that $w \cdot x \le W$ if and only if $\overline{w} \cdot x \le \overline{W}$ for every vector  $x \in \{0, 1\}^r$.
\end{proposition}
By the consequence of~\Cref{prop:bounding-vector-size}, each $|\overline{w}_i|$ can be encoded with $\cOO(r^3+r^2\log{N})$ bits. 
\vspace{-8pt}
\subparagraph*{Parameterized Complexity, Kernelization, and W-hierarchy.} 
A parameterized problem $L$ is a set of instances
$(x, k) \in \Sigma^{*}\times \mathbb{N}$ where $\Sigma$ is a finite alphabet and $k \in \mathbb{N}$ is a parameter.
A parameterized problem $L \subseteq \Sigma^* \times \mathbb{N}$ is {\em fixed-parameter tractable} (or FPT) if given $(x, k) \in \Sigma^{*}\times \mathbb{N}$, there is an algorithm $\mathcal{A}$ (called {\em FPT algorithm}) that correctly decides if $(x, k) \in L$ in $f(k)|x|^{\mathcal{O}(1)}$-time for some computable function $f : \mathbb{N}\rightarrow \mathbb{N}$.
A parameterized problem $L \subseteq \Sigma^{*} \times \mathbb{N}$ admits a {\em kernelization} if there is an algorithm that, given an instance $(x, k)$ of $L$, outputs in time polynomial in $|x| + k$ an equivalent instance $(x', k')$ of $L$ such that $|x'| + k' \leq g(k)$ for some computable function $g : \mathbb{N} \rightarrow \mathbb{N}$.
The instance $(x', k')$ is called a kernel for the instance $(x, k)$. If $g(k)$ is $k^{\mathcal{O}(1)}$, then we say that $L$ admits a polynomial kernel.
It is well-known due to~\cite{downey2013fundamentals,cygan2015parameterized,fomin2019subquadratic} that a decidable parameterized problem is FPT if and only if it admits a kernelization.

Within parameterized problems, the W-hierarchy may be seen as the parameterized equivalent to the class NP of classical decision problems.
Without entering into details (see \cite{cygan2015parameterized,downey2013fundamentals} for the formal definitions), a parameterized problem being W-hard (respectively, para-NP-hard) can be seen as a strong evidence that this problem is not FPT (respectively, XP).
Parameterized complexity also has a completeness theory: 
Many parameterized problems that have been classified as being complete under parameterized reductions 
W-hierarchy $\text{FPT} \subseteq \text{W[1]} \subseteq \text{W[2]} \subseteq \ldots \subseteq \text{XP}$,
where XP is the class of problems solvable in $\cOO(|x|^{f(k)})$ time for some computable function $f$.
Let $A, B \subseteq \Sigma^{*}\times \mathbb{N}$ be two parameterized problems.
A {\em parameterized reduction} from $A$ to $B$ is an algorithm that, given an instance $(x, k)$ of $A$, outputs an equivalent instance $(x', k')$ of $B$ such that $k' \leq g(k)$ for some computable function $g : \mathbb{N} \rightarrow \mathbb{N}$, and the running time is $f(k) \cdot |x|^{\cOO(1)}$ for some computable function $f : \mathbb{N} \rightarrow \mathbb{N}$.

\begin{proposition}[Theorem 4, \cite{damaschke_parameterized_nodate}]
    \label{prop:enum-vc}
    Given a graph $G$ and a positive integer $k$, all the vertex cover of $G$ of size at most $k$ can be enumerated in $\cOO(m + 2^kk^2)$ time and $\cOO(2^k)$ space.
\end{proposition}

\begin{observation}
    Let $(G, H, w, k)$ be an instance of \wmmfg.
    If $M$ is a matching in $G$ and a vertex cover of $H$, then $w(M)\ge |M|\ge \vc(H)$. 
\end{observation}
\begin{claimproof}
    Since $M$ is a vertex cover of $H$, by the definition of the vertex cover number, we have $|M|\ge \vc(H)$.
    Moreover, $w(M) = \sum\limits_{e\in M}w(e)\ge \sum\limits_{e\in M}1 = |M|$ as $w(e)\ge 1$ for every edge $e\in E(G)$. 
    Hence, $w(M)\ge |M|\ge \vc(H)$. 
\end{claimproof}
\begin{lemma}
    \label{lem:sat-to-matching}
    Given an instance $(G, H, w, k)$ of \wmmfg, there is a polynomial time algorithm that finds either a matching in $G$ that is a vertex cover $H$ or correctly conclude that no such matching exists.
\end{lemma}
\begin{proof}
    Let $(G, H, w, k)$ be an instance of \WMMFG\ where $G$, $H$, $k$, and $w$ is the primary graph, forcing graph, the required weight of a solution and a weight function $w:E(G)\to\mathbb{Q}_{\ge 1}$ respectively.
    We construct a 2-\sat\ formula $\varphi$ for $(G, H, w, k)$ instance and introduce a boolean variable $x_e$ for every edge $e\in E(G)$ such that $x_e = 1$ if and only if $e$ is elected in a feasible matching.
    Now, we provide a boolean formula for \WMMFG\ problem as follows:
    \[
        \varphi=\varphi_{\rm MM}\land\varphi_{\rm VC};
    \text{ where }
        \varphi_{\rm MM}=\bigwedge_{\substack{e,f\in E(G),\\
        e\neq f,\, e\cap f\neq\emptyset}}(\neg x_e\lor\neg x_f),
        \text{ and }
        \varphi_{\rm VC}=\bigwedge_{ef\in E(H)}(x_e\lor x_f).
    \]
    Here, the notation $e\cap f\neq\emptyset$ means that the two edges share at least one endpoint in the primary graph $G$.
    Moreover, the first part $\varphi_{\rm MM}$ of the formula $\varphi$ ensures the matching constraint while the second part $\varphi_{\rm VC}$ ensures the vertex cover constraint of \WMMFG.
    Since every clause has two literals, $\varphi$ is a 2-\cnf\ formula.
    Now, we prove the equivalence of 2-\sat\ problem and \WMMFG\ problem. 
    \begin{claim}
        \label{clm:sat-to-matching}
        The formula $\varphi$ is satisfiable if and only if the \WMMFG\ instance admits a feasible matching.
        Moreover, a feasible matching can be constructed in polynomial time whenever one exists.
    \end{claim}
    \begin{claimproof}
        For forward $(\Rightarrow)$ direction, let $\varphi$ has a satisfying assignment.
        Define $M=\{e\in E(G)\mid x_e=1\}$. 
        Consider any two distinct edges $e,f\in M$.
        If they shared an endpoint in $G$, then $\varphi_{\rm MM}$ would contain the clause $\neg x_e\lor\neg x_f$, which would be false under the assignment.
        This contradicts satisfiability.
        Therefore, $M$ is a matching in $G$.
        Now, consider an arbitrary edge $ef\in E(H)$.
        The formula contains the clause $x_e\lor x_f.$
        Since the assignment satisfies $\varphi$, at least one of $x_e,~x_f$ equals $1$.
        Thus, at least one of $e,f$ belongs to $M$.
        Consequently, $M$ is a vertex cover of $H$.
        Hence, $M$ is a feasible matching to the instance $(G, H, w, k)$ of \WMMFG.
        
        For backward $(\Leftarrow)$ direction, let $M\subseteq E(G)$ be a feasible matching to the instance $(G, H, w, k)$ of \WMMFG.
        Assign $x_e=1$ $\Longleftrightarrow$ $e\in M.$
        Because $M$ is a matching, no two edges sharing an endpoint in $G$ are simultaneously selected.
        Thus, all clauses of $\varphi_{\rm MM}$ are satisfied.
        Because $M$ is a vertex cover of $H$, every forcing edge has at least one endpoint in $M$.
        Hence, all clauses of $\varphi_{\rm VC}$ are satisfied.
        Therefore, $\varphi$ is satisfiable.
        
        Finally, $\varphi$ has one variable $x_e$ for each edge $e\in E(G)$ and at most $O(|E(G)|^2+|E(H)|)$ clauses.
        Given a 2-\cnf\ formula with $p$ variable and $q$ clauses, its satisfiability can be determined in $\cOO(p+q)$ time using the implication graph and strongly connected components~\cite{Aspvall1979TwoSAT}.
        Moreover, a satisfying assignment can be recovered in $\poly(n)$ time.
        Thus, a feasible matching can be computed in polynomial time.
    \end{claimproof}
    This completes the proof of the lemma.
\end{proof}
By the consequence of \Cref{lem:sat-to-matching}, it is easy to say that an instance $(G, H, w, k)$ of \WMMFG\ is \yesinst\ if the feasible matching $M$ constructed in \Cref{clm:sat-to-matching} corresponding to the instance $(G, H, w, k)$ is of size at least $k$.
Otherwise, it must be that $\sum\limits_{e\in M}w(e)<k$.
The same goes for \MMFG\ if we set $w:E(G)\to \{1\}$ in \WMMFG. 

\section{NP-Hardness of \MMFG}

In this section, we provide a reduction concerns the decision version of the {\sc Minimum Weighted 2-SAT-3} with unitary weights, under the additional constraint that each variable appears at most three times overall and each literal appears at most twice (equivalently, each variable occurs at most twice positively and at most twice negatively).
We refer to this restricted problem as \twosat.
For a satisfying truth assignment $\tau $, its weight is defined as the number of variables set to \true.

\defparproblem{\twosat}{A 2-{\sc SAT} formula $\varphi$ with $n$ variables $\{x_1, \dots, x_n\}$ and $m$ clauses $\{C_1, \dots, C_m\}$ such that each variable $x_i$ appears at most 3 times and each literal ($x_i$ or $\neg x_i$) appears at most 2 times and $L \in \mathbb{N}$}{$L$}{Does there exist a satisfying assignment $\tau$ that sets at most $L$ variables to \true?}

By inspecting the proof of the {\sf APX-Completeness} result for the unitary-weight {\sc Min Weighted 2-SAT-3} problem given in~\cite{alimonti1997complexity}, one can show that this special variant remains {\sf APX-Complete}, hence {\nphard}. 
Moreover, the {\sf NP-Completeness} of its decision version follows directly from the same reduction.
Our reduction is inspired from a reduction of {\wmmfg} with $2$-ladder from~\cite{darmann_paths_2011}.

{\MmfgNPhardness*}
\begin{proof}
    To prove MMFG is {\nphard}, we provide a reduction from \twosat\ problem to MMFG.
    Given a {\twosat}-instance $(\varphi, L)$, we construct an equivalent MMFG-instance $(G, \widehat{G}, k)$ such that \twosat\ is a \yesinst\ if and only if MMFG is a \yesinst\, where $G$, $\widehat{G}$ and $k$ are the primary graph, forcing graph and budget for MMFG respectively.

    Let $\varphi$ has $n$ variables, say $x_1, \dots, x_n$, and $m$ clauses, say $C_1, \dots, C_{m}$.
    We construct an instance $(G, \widehat{G}, k)$ of MMFG as follows: 
    \begin{itemize}
        \item \textbf{Primary Graph $G$:}
        \begin{itemize}
            \item \textbf{Variable gadgets:} For each variable $x_i$ ($i\in [n]$), we create a path $P_4$ with vertices $(a_i, b_i, c_i, d_i)$ and edges $a_i b_i, b_i c_i$, and $c_i d_i$.
            The middle edge $b_i c_i$ represents the positive literal $x_i$ and the two outer edges $a_i b_i$ and $c_i d_i$ represent the negative literal $\neg x_i$.
            Say, $x_{i1}= b_ic_i$, $\bar{x}_{i1}=a_ib_i$, and $\bar{x}_{i2}=c_id_i$. 
            \item \textbf{Clause gadgets:} For each clause $C_j$ ($j\in [m]$), we create a path $P_3$ such that each of the two edges corresponds to a literal of $C_j$.
            If $x_{i}$ is a literal of $C_j$, then the corresponding clause edge is denoted by $h_{i1}^j$ if this is the first occurrence of $x_i$ in $\varphi$.
            If this is the second occurrence of $x_i$ in $\varphi$, then the corresponding edge is denoted by $h_{i2}^j$.
            	Similarly, if $\neg x_i$ is a literal of $C_j$, then the corresponding clause edge is denoted by $\bar{h}_{i1}^j$ when this is the first occurrence of $\neg x_i$ and the corresponding clause edge is denoted by $\bar{h}_{i2}^j$ when this is the second occurrence of $\neg x_i$.
			For the ease of presentation, we use $e_{j, 1}$ and $e_{j, 2}$ denote the edges for the clause gadget of $C_j$.            	
        
        \end{itemize}
        
        Observe that the primary graph $G$ is the disjoint union of $P_4$s and $P_3$s such that every $P_4$ corresponds to a variable gadget and every $P_3$ corresponds to a clause gadget.
        Hence,
        \[
        E(G)=\bigcup_{i=1}^n\{a_i b_i, b_i c_i, c_i d_i\}\;\cup\;\bigcup_{j=1}^m\{e_{j,1}, e_{j,2}\}.
        \]
        \item \textbf{Forcing Graph $\widehat{G}$:} The vertex set of $\widehat{G}$ is $E(G)$.
        For every occurrence of a literal in $\varphi$, we add one edge in $\widehat{G}$ as follows:
        \begin{itemize}
            \item If literal $x_i$ appears in clause $C_j$, let $h_{i\ell}^j$ be the clause edge labelled by this occurrence ($\ell\in\{1,2\}$).
            Then, add the edge $x_{i1}h_{i\ell}^j$ to $\widehat{G}$.
            \item If literal $\neg x_i$ appears in clause $C_j$, let $\bar h_{i\ell}^j$ be the corresponding clause edge.
            Then, add the edge $\bar{x}_{i\ell}\bar{h}_{i\ell}^j$ to $\widehat{G}$.
        \end{itemize}
        \item \textbf{Budget:} Set $k= 2n+m-L$.
    \end{itemize}
    Now, we prove the correctness of our reduction.
    \begin{claim}
    If $(\varphi, L)$ is a \yesinst, then $(G,\widehat{G},k)$ is a \yesinst.
    \end{claim}
    \begin{claimproof}
        Let $\tau$ be a satisfying assignment with $t\le L$ \true\ variables.
        Build a matching $M\subseteq E(G)$ as follows:
        \begin{itemize}
            \item For each variable $x_i$ ($i \in [n]$):
            \begin{itemize}
                \item If $\tau(x_i)=\true$, put the middle edge $x_{i1}$ into $M$.
                \item If $\tau(x_i)=\false$, put both outer edges $\bar x_{i1}$ and $\bar x_{i2}$ into $M$.
            \end{itemize}
            \item For each clause $C_j = (\ell_{j,1}\lor\ell_{j,2})$:
            Since $\tau$ satisfies $\varphi$, at least one literal in $C_j$ is \true.
            Choose one clause edge as follows:
            \begin{itemize}
                \item If exactly one literal is \true, take the clause edge corresponding to the \false\ literal.
                \item If both literals are \true, take the clause edge of the first literal (say $e_{j,1}$).
            \end{itemize}
            Put that chosen clause edge into $M$.
        \end{itemize}
        We check that $M$ is a matching:
        \begin{itemize}
            \item Within each variable gadget, we either take only the middle edge or the two outer edges - these are pairwise non-incident.
            \item Within each clause gadget, we take at most one edge (by construction).
            \item Different gadgets are disjoint, so no edges share a vertex.
        \end{itemize}
        Hence, $M$ is a matching. Its size is $|M| = \bigl(2(n-t) + t\bigr) + m = 2n - t + m.$
        Since $t\le L$, we have $|M| \ge 2n + m - L = k$.

        Now we verify that $M$ is a vertex cover of $\widehat{G}$. Consider any edge $\{u,v\}\in E(\widehat{G})$. There are two cases:
        \begin{description}
            \item[Case-(i)] $u = x_{i1}$ (middle edge of $x_i$) and $v = h_{i\ell}^j$ (clause edge for $x_i$ in $C_j$).
            Since we put at most one clause edge per clause into $M$, it might happen that $v\notin M$.
            But then we need to show that $u\in M$.
            Observe that $u\in M$ exactly when $\tau(x_i)=\true$.
            Because the clause edge $v$ was chosen only if the literal $x_i$ is \false (when exactly one literal \true) or we took the first edge arbitrarily.
            However, we must ensure that if $x_i$ is \false, then $x_{i1}\notin M$, so the only way to cover $\{u,v\}$ is to have $v\in M$.
            In our construction, when $x_i$ is \false, we never put $x_{i1}$ into $M$, but we do put $\bar x_{i1},\bar x_{i2}$ instead.
            For the edge $\{x_{i1}, v\}$ to be covered, we need $v\in M$.  
            Suppose $\tau(x_i)=\false$ and $x_i$ appears in $C_j$.
            Then $x_i$ is \false, so $C_j$ must be satisfied by the other literal, say $\ell_{j,2}$.
            In that case our rule says: take the clause edge of the \false literal.
            Since $x_i$ is \false, we take the clause edge corresponding to $x_i$, i.e., $v$ itself.
            Thus, $v\in M$ and the edge is covered.
            If both literals are \true, then $x_i$ is \true, so $x_{i1}\in M$, covering the edge irrespective of $v$.
            Hence, in all cases the edge is covered.
            \item[Case-(ii)] $u = \bar x_{i\ell}$ (outer edge of $x_i$) and $v = \bar h_{i\ell}^j$ (clause edge for $\neg x_i$).
            Similarly, if $\tau(x_i)=\true$, then $\neg x_i$ is \false.
            The clause must be satisfied by the other literal, so we take the clause edge of the \false literal $\neg x_i$, i.e., $v\in M$.
            If $\tau(x_i)=\false$, then $\neg x_i$ is \true, so $\bar x_{i1},\bar x_{i2}\in M$ (both outer edges are in $M$), covering the edge.
        \end{description}
        Thus, every edge of $\widehat{G}$ has at least one endpoint in $M$.
        Therefore, $M$ is a vertex cover of $\widehat{G}$.
        This shows that $(G,\widehat{G},\ell)$ is a \yesinst.
    \end{claimproof}
    
    \begin{claim}
        If $(G,\widehat{G},\ell)$ is a \yesinst, then $(\varphi, L)$ is a \yesinst.
    \end{claim}
    
    \begin{claimproof}
        Suppose there exists a matching $M\subseteq E(G)$ with $|M|\ge 2n+m-L$ and $M$ is a vertex cover of $\widehat{G}$. For each variable $i$, define the truth assignment $\tau$ as follows:
        \[
        \tau(x_i)=\true\;\Longleftrightarrow\; x_{i1}\in M.
        \]
        (If $x_{i1}\notin M$, we set $\tau(x_i)=\false$.)

        Take the two clause edges of $C_j$: call them $f$ and $g$.
        They are adjacent in $\widehat{G}$ to variable edges $u_f$ and $u_g$ respectively. Since $M$ is a matching, it contains at most one of $\{f,g\}$.
        We claim that at least one of $u_f, u_g$ is in $M$.
        Indeed, suppose for contradiction that $u_f\notin M$ and $u_g\notin M$.
        Then to cover the edge $\{u_f, f\}$ we must have $f\in M$.
        Similarly, to cover $\{u_g, g\}$ we must have $g\in M$.
        But then $f,g\in M$, impossible because they share the clause gadget vertex $C_j$.
        Therefore, at least one of $u_f, u_g$ belongs to $M$.
        By definition, $u_f\in M$ means the literal on $f$ is \true under $\tau$; $u_g\in M$ means the literal on $g$ is \true. 
        Hence, $C_j$ is satisfied.

        Thus, $\tau$ satisfies $\varphi$.
        It remains to bound the number of \true\ variables.
        Let $t$ be the number of $i$ such that $x_{i1}\in M$ (i.e., \true\ variables).
        For each variable $i$ with $x_{i1}\in M$, the matching $M$ can contain at most one edge from that $P_4$ (the middle edge), so the contribution from that variable is exactly $1$.
        For a variable $i$ with $x_{i1}\notin M$, the matching may contain $0$, $1$, or $2$ edges from its $P_4$ (the two outer edges are disjoint, so both can be taken).
        Let $z$ be the number of variables for which we take exactly $2$ edges from the $P_4$ (i.e., both outer edges are in $M$).
        Then $t+z\le n$, and the total number of variable edges in $M$ is $t + 2z$.
        The clause edges in $M$ are at most $m$ (one per clause gadget, because a clause $P_3$ contributes at most one edge to a matching).
        Hence, $|M| \le (t + 2z) + m. $
        We also have $z \le n - t$ (since $z$ variables with both outer edges are among the $n-t$ variables with $x_{i1}\notin M$).
        Therefore, $|M| \le t + 2(n-t) + m = 2n - t + m.$
        The given lower bound $|M| \ge 2n + m - L$ implies that
        \[
        2n + m - L \le |M| \le 2n - t + m \quad\Longrightarrow\quad -L \le -t \quad\Longrightarrow\quad t \le L.
        \]
        Hence, the satisfying assignment $\tau$ sets at most $L$ variables to \true, so $(\varphi, L)$ is a \yesinst.
    \end{claimproof}
    Both directions have been established, completing the reduction. Since \twosat\ is \nphard (in fact \apxhard), \mmfg\ is \nphard (and \apxhard) as well.
\end{proof}


\section{W[1]-Completeness of \MMFG\ parameterized by \diss(G)}
In this section, we show the \wcomplete {\sf ness} of \mmfg\ when parameterized by the dissociation number of the primary graph.
To prove that we provide two parameterized reductions; one from \MMFG\ to a {\sf W[1]} problem to show that $\MMFG\in {\sf W[1]}$; and one from a \whard\ problem to \MMFG\ to show that \MMFG\ is \whard.
It is well-known due to~\cite{DOWNEY1995109,FELLOWS200953}  that \mis\ is \wcomplete\ when parameterized by $k$.

\defdecproblem{\mis\ (\MIS)}{A graph $G=(V, E)$, an integer $k$, and a partition of $V$ into $k$ sets $V_1, V_2, \ldots, V_k$, i.e. $V = \bigsqcup\limits_{i\in [k]}V_i$, such that $V_i$ induces a clique in $G$ for each $i\in [k]$.}{Does there exist an independent set $S\subseteq V$ of size $k$ such that $|S\cap V_i|=1$ for all $i\in [k]$?}

\label{sec:w1-complete}
\subparagraph*{W-Hardness of \MMFG\ parameterized by Dissociation Number of The Primary Graph.}
Our next result is based on a parameterized reduction from \mis\ as we state below.
\begin{restatable}{theorem}{DissPrimaryHardness}
    \label{w-hard-diss-G}
    \mmfg, parameterized by the dissociation number of the primary graph, is W[1]-hard even when the treewidth of the primary graph is at most 2. 
\end{restatable}

\begin{proof}
    We provide a parameterized reduction from \MIS\ defined as below:
    \vspace{-8pt}
    \subparagraph{Construction Procedure.}
    Given an instance $(G, k, V_1, V_2, \dots, V_{k})$ of \MIS, we construct an instance $(\widehat{G}, H, \widehat{k})$ of \MMFG\ parameterized by dissociation number \diss($\widehat{G}$) where $\widehat{G}$, $H$ and $\widehat{k}$ are the primary graph, forcing graph and budget for the solution size of the instance $(\widehat{G}, H, \widehat{k})$ of \MMFG.
    For the sake of simplicity, assume that $n= |V(G)|$ and $V_i= \{v_1^i, v_2^i, \dots, v_{|V_i|}^i\}$ for each $i\in [k]$. 
    The construction procedure is as following:
    \begin{description}
        \item[Primary Graph $\widehat{G}$:] 
        The steps for constructing the primary graph $\widehat{G}$ are as following:
        \begin{enumerate}[(i)]
            \item For each $i\in [k]$, introduce a pair of vertices, say $x_1^i$ and $x_2^i$;
            \item\label{vertex-intro} For each $i\in [k]$ and for each $j\in \left[|V_i|\right]$, we introduce an edge $\ell(v_j^i)r(v_j^i)$ corresponding to $v_j^i$ with endpoints $\ell(v_j^i)$ and $r(v_j^i)$. 
            Say the collection of these edges is $E_V$;
            \item For each fixed $i\in [k]$ and for each $j\in \left[|V_i|\right]$, introduce an edge between $\ell(v_j^i)$ and $x_1^i$ and an edge between $r(v_j^i)$ and $x_2^i$. Say the collection of these edges is $E_X$. 
        \end{enumerate}
        \item[Forcing Graph $H$:] The steps for constructing the forcing graph are as following:
        \begin{enumerate}[(i)]
            \item For each edge $e\in \widehat{G}$, introduce a vertex, i.e. $V(H)=E(\widehat{G})$;
            \item Let $v_j^i, v_q^p\in V(G)$.
            $v_j^i$ and $v_q^i$ is adjacent in $G$ if and only if $\ell(v_j^i)r(v_j^i)$ and $\ell(v_q^p)r(v_q^p)$ are adjacent in $H$. 
            Hence, we preserve the adjacency of the given graph $G$ in the forcing graph as well. 
            , i.e. $E(G)\subseteq E(H)$;
            \item For each $i\in [k]$ and for each $j\in \left[|V_i|\right]$, we introduce a path of length 2 corresponding to $v_j^i$, say $P_3^{i,j}:= \ell(v_j^i)x_1^i~$--$~\ell(v_j^i)r(v_j^i)~$--$~r(v_j^i)x_2^i$
        \end{enumerate}
    \end{description}
    Finally, we set $\widehat{k}= n+k$.
    Note that the set $D:= \{x_1^i, x_2^i\mid i\in [k]\}$ is a dissociation set and set $\diss(\widehat{G})=|D|=2k$.
    This completes the description of our reduction procedure.
    Our next claim ensures that the set $D$ is a dissociation set of the primary graph $\widehat{G}$.
    \begin{claim}
        \label{clm:diss-num}
        $D$ is a dissociation set of the primary graph $\widehat{G}$ of size $2k$. 
    \end{claim}
    \begin{claimproof}
        Observe that after deleting $D$, the remaining vertices are $\{\ell(v_j^i), ~r(v_j^i)\mid i\in [k] \text{ and }j\in [|V_i|]\}$, i.e. $V(G-D)= \{\ell(v_j^i), ~r(v_j^i)\mid i\in [k] \text{ and }j\in [|V_i|]\}$.
        By the construction, $E(G-D)= E_V$, i.e. the edges of $G-D$ are $\ell(v_j^i)r(v_j^i)$ for all $i\in [k]$ and $j\in [|V_i|]$.
        Hence, the only neighbor of $\ell(v_j^i)$ is $r(v_j^i)$ and the only neighbor of $r(v_j^i)$ is $\ell(v_j^i)$ for each $i\in [k]$ and $j\in [|V_i|]$. 
        Therefore, $\Delta(G-D)=1$, implying that $D$ is a dissociation set of size $2k$. 
    \end{claimproof}
    Therefore, the considered parameter, the dissociation number $\diss(\widehat{G})$, is a function of the parameter $k$ of \MIS, i.e. $\diss(\widehat{G})= 2k\le g(k)$.
    \begin{claim}
        The primary graph $\widehat{G}$ has treewidth at most 2.
    \end{claim}
    \begin{claimproof}
        We construct a tree decomposition $(T,\mathcal{B})$ of $\widehat{G}$ of width at most $2$.
        For every $i\in[k]$ and $j\in[|V_i|]$, define bags $B_{i,j}=\{x_1^i,\ell(v_j^i),r(v_j^i)\}$ and $C_{i,j}=\{x_1^i,x_2^i,r(v_j^i)\}.$
        Moreover, for every $i\in[k]$, introduce the bag $D_i=\{x_1^i,x_2^i\}$.
        Let $T$ be the tree whose vertices correspond to these bags, with edge set $E(T)=\{B_{i,j}C_{i,j},C_{i,j}D_i\mid i\in[k],\,j\in[|V_i|]\}\cup\{D_iD_{i+1}\mid i\in[k-1]\}.$

        We claim that $(T,\mathcal{B})$ is a valid tree decomposition.
        Clearly, every vertex of $\widehat{G}$ belongs to some bag as $V(\widehat{G})= \bigcup\limits_{i\in[k]}\left(\{x_1^i,x_2^i\}\cup\bigcup_{j\in[|V_i|]}\{\ell(v_j^i),r(v_j^i)\}\right)$.
        Furthermore, for every $i\in[k]$ and $j\in[|V_i|]$, the edges $x_1^i\ell(v_j^i)$ and $\ell(v_j^i)r(v_j^i)$ are contained in $B_{i,j}$, while $x_2^ir(v_j^i)$ is contained in $C_{i,j}$. Thus, every edge of $\widehat{G}$ is covered.
        For the connectedness condition, the bags containing $x_1^i$ induce the subtree consisting of $D_i$ and all $B_{i,j},C_{i,j}$, whereas those containing $x_2^i$ induce the star centered at $D_i$ with leaves $C_{i,j}$.
        Moreover, each $\ell(v_j^i)$ appears only in $B_{i,j}$, and each $r(v_j^i)$ appears precisely in the adjacent bags $B_{i,j}$ and $C_{i,j}$.
        Hence, the connectedness condition holds for every vertex of $\widehat{G}$.
        Finally, since every bag has size at most $3$, we conclude that $\tw(\widehat{G})\leq 2$.
    \end{claimproof}

    \begin{claim}
        \label{clm:correctness}
        $(G, k, V_1, V_2, \dots, V_k)$ is a \yesinst\ if and only if $(\widehat{G}, H, n+k)$ is a \yesinst.
    \end{claim}
    \begin{claimproof}
        For forward ($\Rightarrow$) direction, let $(G, k, V_1, V_2, \dots, V_k)$ be a \yesinst\ of \MIS.
        It implies that there exist an independent set $I$ of size $k$ to the instance $(G, k, V_1, V_2, \dots, V_k)$. 
        Moreover, there exists exactly one vertex $v$ in each $V_i$ such that $v\in I$.
        In the construction of the primary graph, we introduce an edge $\ell(v_j^i)r(v_j^i)$ for each vertex $v_j^i\in V(G)$.
        Now, define \[
        M:= \begin{cases}
            \{\ell(v_j^i)r(v_j^i)\} & \text{if } v_j^i\in V(G)\setminus I\\
            \{\ell(v_j^i)x_1^i, r(v_j^i)x_2^i\} & \text{if } v_j^i\in I
        \end{cases}
        \]
        We claim that $M$ is a solution to the instance $(\widehat{G}, H, n+k)$.
        By the definition of $M$, it is clear that the edges in $M$ do not share any endpoints.
        Hence, $M$ is a matching in $\widehat{G}$. 
        Note that for each $v_j^i\in I$, we choose two edges $\ell(v_j^i)x_1^i $ and $ r(v_j^i)x_2^i$, i.e. $2k$ edges, and for each $v_j^i\in V(G)\setminus I$, we choose only one edge, i.e. $n-k$ edges.
        It ensures the size of $M$ is $n+k$. 

        Now, we prove that $M$ is a vertex cover to $H$.
        By the construction of the forcing graph, note that the collection of edges $\{\ell(v_j^i)r(v_j^i) \mid j\in [|V_i|]\}$ for each $i\in [k]$ makes a clique in the forcing graph, say these collections of cliques are $K^1, K^2, \dots, K^k$.
        By the construction, it is clear that $K^i\cong G[V_i]$ for each $i\in [k]$. 
        Now, there are three types of edges $uv$ in $H$ such that $u, v\in K^i$; $u\in K^i$ and $v\in K^j$ where $i\neq j$; or $u\in K^i$ and $v\in E_X$.
        Since only one vertex of the forcing graph from each of these $k$-cliques belongs to $I$ and $M$ contains all the edges $x\in (\bigcup\limits_{i\in [k]}K^i)\setminus I$, it implies that all the edges of type $u, v\in K^i$ are covered.
        Now, if $u\in K^i$ and $v\in K^j$ such that $i\neq j$: since all the vertices of each $K^i$ but one vertex in $I$ is in $M$, the only possibility, that $uv$ is not covered so far, is $u, v\in I$.
        However, $I$ is an independent set, it implies that $uv\notin E(G)$.
        Finally, if $u\in K^i$ and $v\in E_X$: it implies that $u$ and $v$ must be of the form $\ell(v_j^i)r(v_j^i)$ and $\ell(v_j^i)x_1^i$ or $r(v_j^i)x_2^i$, respectively by the construction of the primary graph.
        Moreover, $uv\in E(P_3^{i,j})$ for some $i\in [k]$ and $j\in [|V_i|]$.
        If $u\in I$ then $M$ contains both the edges of $\ell(v_j^i)x_1^i$ and $r(v_j^i)x_2^i$, it implies that $u$ must be one of these two edges for some $i\in [k]$ and $j\in [|V_i|]$. 
        Hence, it is covered.
        Therefore, $M$ is a solution to the instance $(\widehat{G}, H, n+k)$.

        For backward $(\Leftarrow)$ direction, $(\widehat{G}, H, n+k)$ be a \yesinst.
        It implies that there exists a matching $M$ of size at least $n+k$ to the instance $(\widehat{G}, H, n+k)$.
        We claim that $|M|= n+k$.
        As $|V(\widehat{G})|=2n+2k$, the size of any maximum matching is $n+k$.
        Hence, $|M|= n+k$. 

        Since $M$ is a vertex cover of $H$, a matching of $\widehat{G}$ and $H$ contains a collection of induced paths $P_3^{i,j}=\ell(v_j^i)x_1^i~$--$~\ell(v_j^i)r(v_j^i)~$--$~r(v_j^i)x_2^i$ of length 2, it implies that either $\ell(v_j^i)r(v_j^i)\in M$ or $\ell(v_j^i)x_1^i, ~r(v_j^i)x_2^i\in M$ for each $i\in [k]$ and $j\in [|V_i|]$.
        It means that the edges $\ell(v_j^i)x_1^i, ~r(v_j^i)x_2^i$ must appear as a pair in the solution $M$ to cover the edges of $P_3^{i,j}$.
        Let there be $r$ pair of these edges in $M$.
        It implies that $n-r$ edges in $M$ must belong to $\bigcup\limits_{i\in [k]}K^i\subseteq V(H)$.
        Hence, $|M| = n-r+2r$, implying that $n+k = n+r$.
        Therefore, $r = k$. 
        Define $I:= \{v_j^i \mid \ell(v_j^i)x_1^i, ~r(v_j^i)x_2^i\in M\}$. 
        Clearly $|I| = r = k$.
        
        Finally, we claim that $I$ is an independent set of $G$. 
        For the sake of contradiction, assume that $I$ is not an independent set of $G$. 
        It implies that there exist two vertices $u, v\in I$ such that $uv\in E(G)$.
        Now, there are two possibilities that either (i) $u, v\in V_i$ for some $i\in [k]$ or (ii) $u\in V_i$ and $v\in V_j$ for some $i, j\in [k]$ such that $i\neq j$.
        For the situation (i) $u, v\in V_i$ for some $i\in [k]$: it implies that $\{\ell(u)x_1^i, r(u)x_2^i, \ell(u)x_1^i, r(u)x_2^i\}\subseteq M$, which is not possible as $M$ is a Matching in $\widehat{G}$ and these edges share endpoints at $x_1^i$ and $x_2^i$. 
        Therefore, the situation (i) is not possible.
        Now, the situation (ii) $u\in V_i$ and $v\in V_j$ for some $i, j\in [k]$ such that $i\neq j$: it implies that there exists an edge between $\ell(u)r(u)$ and $\ell(v)r(v)$ in the forcing graph $H$ as well by the construction procedure.
        Neither $\ell(u)r(u)$ nor $\ell(v)r(v)$ is in $M$, but they are adjacent in $H$ then $M$ is not a vertex cover of $H$ which is a contradiction. 
        Therefore, $I$ is an independent set of $G$ of size $k$ and by construction $I\cap V_i$ contains exactly one vertex.
        Hence, $(G, k, V_1, V_2, \dots, V_k)$ is a \yesinst\ for \MIS. 
    \end{claimproof}
    Note that the parameter for \MMFG\ is $\diss(\widehat{G})=2k$ and the parameter for \MIS\ is $k$.
    \Cref{clm:diss-num} and \ref{clm:correctness} ensure the correctness of the parameterized reduction from \MIS\ to \mmfg.
    This completes the proof of the theorem.
\end{proof}
\vspace{-8pt}
\subparagraph*{\MMFG\ is in W[1] when parameterized by the dissociation number of the primary graph.}
Before proving \Cref{thm:w1-diss-G}, we provide a following crucial lemma which sets a base to our reduction from \MMFG\ to \MIS.
\begin{lemma}
    \label{lem:mmfg-yes-inst}
    Let $(G, H, k)$ be an instance of \mmfg\ and $D$ be a minimum dissociation set of the primary graph $G$ with cardinality $d$, \ie\ $|D|=d$.
    $(G, H, k)$ instance is a \yesinst\ if and only if there exists a matching $Z\subseteq E(G)\setminus E(G-D)$
    such that $M_Z$ is a vertex cover of $H$ and $M_Z\ge k$ where $M_Z = Z\cup \{e\in E(G-D)\mid e\cap e'= \emptyset, ~\forall e'\in Z\}$.
\end{lemma}
\begin{proof}
    For the sake of simplicity, assume that $X = E(G-D)$, $Y = E(G)\setminus X$. 
    Note that $X$ is a collection of independent edges in $G$ as $D$ is a dissociation set.
    Hence, $X$ is a matching in $G$. 
    For the forward ($\Rightarrow$) direction, let $M$ be a solution to $(G, H, k)$ and set $Z = M\cap Y$. 
    Since $M$ is matching of $G$, every edge in $M\cap X$ is disjoint from $Z$.
    Hence, $M\subseteq M_Z$ implying that $|M_Z|\ge |M|\ge k$.
    Since $M$ is a vertex cover of $H$ and $M\subseteq M_Z$, $M_Z$ is a vertex cover of $H$ as well.

    For the backward ($\Leftarrow$) direction, observe that each edge in $Y$ has at least one endpoint in $D$. 
    Hence, at most $d$ edges can be a part of a solution to $(G, H, k)$ instance.
    Implying that every matching $Z\subseteq Y$ has $|Z|\le |D| = d$ edges.
    If there exists a set $Z\subseteq Y$ such that $M_Z$ is a vertex cover of $H$ and $|M_Z|\ge k$ then it must be that $(G, H, k)$ is a \yesinst\ as $M_Z$ is a matching.

    This completes the proof of lemma. 
\end{proof}
\begin{observation}
    \label{obs:matching-bound-d}
    Let $(G, H, k)$ be an instance of \MMFG, $D$ be a minimum dissociation set, $X = E(G-D)$ and $Y = E(G)\setminus X$.
    The size of a maximum matching $M$ of $G$ is at most $|X|+|D|$.
\end{observation}
\begin{proof}
    Note that the set $X$ and $Y$ creates a partition of the edge set $E(G)$, i.e., $E(G)= X\sqcup Y$.
    Let $M$ be a maximum matching.
    Clearly, $M = (M\cap X) \cup (M\cap Y)$ and $|M\cap X|\le |X|$.
    By the definition of set $Y$, at least one endpoint of each edge in $Y$ is in $D$.
    Hence, a matching can have at most $|D|$ edges from $Y$.
    Implying that $|M\cap Y|\le |D|$.
    Therefore, $|M|\le |X|+|D|$.  
\end{proof}
By the consequence of \Cref{obs:matching-bound-d}, if $k> |X|+|D|$ then $(G, H, k)$ is a \noinst. 
\begin{restatable}{theorem}{MmmfgDissGWone}
    \label{thm:w1-diss-G}
    \mmfg, parameterized by the dissociation number of the primary graph, is in W[1]. 
\end{restatable}
\begin{proof}
    To prove theorem, we provide a parameterized reduction from \MMFG\ to \MIS.
    \vspace{-8pt}
    \subparagraph*{Construction Procedure.} Given an instance $(G, H, k)$ of \MMFG, we construct an instance $(\widehat{G}, \ell, V_1, V_2, \dots, V_{\ell})$ of \MIS\ in the following steps:
    \begin{description}
        \item[Step-1:] We first compute a minimum dissociation set $D$ and the dissociation number $\diss(G)=d$ of $G$ in $\cOO(1.713^d\poly(n))$~\cite{TSUR20191}.
        Let $X = E(G-D)$ and $Y = E(G)\setminus X$.
        If $D = \emptyset$ then \begin{itemize}
            \item we output a trivial \yesinst\ of \MIS\ if $(G, H, k)$ is a \yesinst; and
            \item we output a trivial \noinst\ of \MIS\ if $(G, H, k)$ is a \noinst.
        \end{itemize} 
        From now onwards, we assume that $D\neq \emptyset$.
        Now, we fix any arbitrary ordering to the vertices $D$, say $D = \{z_1, z_2, \dots, z_d\}$.
        \item[Step-2:] Now, we provide a partition of the set of edges in $Y$ into $d$ partite sets.
        For each edge $y\in Y$, define $\tau(y) = \min\{i\in [d]\mid z_i \text{ is an endpoint of }y\}$.
        For each $i\in [d]$, let $Y_i = \{y\in Y\mid \tau(y)=i\}$.
        Clearly, $Y$ is a disjoint union of $Y_i$ for all $i\in [d]$, i.e. $Y = \bigsqcup\limits_{i\in [d]}Y_i$.
        For each $y\in Y_i$, we introduce a vertex $v_y$ in the graph $\widehat{G}$.
        Moreover, we introduce an additional arbitrary vertex $\lambda_i$.
        For each $i\in [d]$, define $V_i = \{v_y\mid y\in Y_i\}\cup \{\lambda_i\}$.
        \item[Step-3:]\label{step:3} Let $y, y'\in Y$ such that $y$ and $y'$ shares an endpoint in $G$, and $y\neq y'$.
        Clearly, we introduce an edge $v_yv_{y'}\in E(\widehat{G})$ where $v_y$ and $v_{y'}$ are the corresponding introduced vertices in $\widehat{G}$ of $y$ and $y'$ respectively.
        \item[Step-4:]\label{step:4} Let $yy'\in E(H)$ such that $y\in Y_i$ and $y'\in Y_j$ for some $i, j\in [d]$. 
        If $i\neq j$, we make a complete bipartite graph with the partition $(V_i\setminus\{v_y\}, V_j\setminus\{v_{y'}\})$ in $\widehat{G}$.
        If $i = j$, we delete all the vertices in $V_i\setminus\{v_y, v_{y'}\}$ from $V_i$. 
        \item[Step-5:]\label{step:5} For each $x\in X$, define $Q_x = \{e\in Y\mid \text{$e$ and $x$ shares an endpoint}\}$. 
        Let $xy\in E(H)$ such that $x\in X$ and $y\in Y_j$ for some $j\in [d]$.
        For each $e\in Q_x$ and it is clear that $e\in Y_i$ for some $i\in [d]$
        \begin{itemize}
            \item If $i\neq j$, we make the complete bipartite graph with the partition $(\{v_e\}, V_j\setminus\{v_y\})$ in $\widehat{G}$.
            \item If $i = j$ and $e \neq y$, we delete $v_e$ from $V_i$, i.e., $V_i = V_i\setminus \{v_e\}$.
            \item If $i = j$ and $e = y$, we do nothing.
        \end{itemize}
        \item[Step-6:]\label{step:6} Let $xx'\in E(H)$ such that $x, x'\in X$.
        Again, consider the set $Q_x$ and $Q_{x'}$ defined in \hyperref[step:5]{Step-5}.
        For each pair $(e, f)\in Q_{x}\times Q_{x'}$ such that $e\in Y_i$ and $f\in Y_j$ for some $i, j\in [d]$, we add an edge $v_{e}v_{f}\in E(\widehat{G})$ only if $i\neq j$.
        \item[Step-7:]\label{step:7}
        By \Cref{obs:matching-bound-d}, if $k>|X|+d$ then $(G, H, k)$ is a \noinst.
        Hence, we return a trivial \noinst\ of \MIS.
        Now, we assume $k\le |X|+d$ and introduce $\varepsilon =\max(0, k-|X|)$ additional partite sets.
        Define $\zeta_1 = \{y\in Y\mid y\cap x = \emptyset,~\text{for each } x\in X\}$ and $\zeta_2 = \{\{y,y'\}\mid y, y'\in Y, \text{ $y$ and $y'$ are disjoint and both intersect the same edge of $X$}\}$.
        Let $\zeta = \zeta_1\cup \zeta_2$.
        For each $i\in \{d+1, \dots, d+\varepsilon\}$, we introduce a new partition $V_i = \{\mu_{\{e,i\}}\mid e\in \zeta\}$.
        \item[Step-8:]\label{step:8} For each $e\in \zeta$ and each pair $i_1, i_2\in \{d+1, \dots, d+\varepsilon\}$ such that $i_1\neq i_2$, we introduce an edge $\mu_{\{e, i_1\}}\mu_{\{e, i_2\}}$ in $\widehat{G}$. 
        \item[Step-9:]\label{step:9} For each $j\in \{d+1, \dots, d+\varepsilon\}$ and each $y\in \zeta_1$, say $y\in Y_i$ for some $i\in [d]$, we make a complete bipartite graph with the partition $(\{\mu_{y,j}\}, V_i\setminus \{v_y\})$.
        \item[Step-10:]\label{step:10} For each $j\in \{d+1, \dots, d+\varepsilon\}$, each $e\in \zeta_2$ and each $y\in e$ where $y\in Y_i$ for some $i\in [d]$, we make a complete bipartite graph with the partition $(\{\mu_{e,j}\}, V_i\setminus \{v_y\})$.
        \item[Step-11:]\label{step:11} We make each partition $V_i$ a complete graph. 
        If any of the steps including this one creates multi-edge in graph $\widehat{G}$, we keep of the multiplicity of an edge 1 to make the graph simple.
        If $V_i$ is empty for some $i\in [d+\varepsilon]$ then we return a trivial \noinst\ of \MIS.
    \end{description}
    This completes the description of the construction of an instance $(\widehat{G}, \ell, V_1, \dots, V_{\ell})$ of \MIS\ from an instance $(G, H, k)$ of \MMFG, where $\ell = d+\varepsilon$.

    \begin{claim}
        \label{clm:correctness-d-partites}
        For each $Z\subseteq Y$ such that $|Z\cap Y_i|\le 1$ for all $i\in [d]$, let $I_Z = \{v_z\mid z\in Z\}\cup \{\lambda_i\mid |Z\cap Y_i| = 0\}$. 
        $I_Z$ is an independent set of $\widehat{G}_d$ such that $|I_Z\cap V_i|=1$ for all $i\in [d]$ if and only if $M_Z$ is a vertex cover of $H$ and a matching in $G$, where $\widehat{G}_d = \widehat{G}\left[\bigcup\limits_{i\in [d]}V_i\right]$. 
    \end{claim}
    \begin{claimproof}
        For forward ($\Rightarrow$) direction, let $I_Z$ be an independent set of $\widehat{G}_d$.
        By definition of $I_Z$, it is clear that $I_Z$ contains exactly one vertex from each $V_i$ such that $i\in [d]$ and there is a corresponding $Z\subseteq Y$.
        We claim that $Z$ is a matching in $G$. 
        For the sake of contradiction, assume that there are two edges, $y$ and $y'$ in $Z$, share an endpoint in $G$.
        By the definition of $I_Z$, it must be that $y\in Y_i$ and $y'\in Y_j$ such that $i\neq j$ otherwise $I_Z$ contains two vertices from a partite set which is a contradiction to the assumption that $I_Z$ is an independent set in $\widehat{G}_d$. 
        Since $y$ and $y'$ shares an endpoint, it must be that $v_yv_{y'}\in E(\widehat{G})$ by \hyperref[step:3]{Step-3} where $v_y$ and $v_{y'}$ are the corresponding introduced vertices of $y$ and $y'$ in the construction, respectively.
        It again contradicts the assumption that $I_Z$ is an independent set as both vertices $v_y, v_{y'}\in I_Z$.
        Therefore, $Z$ is a matching in $G$. 

        Now, we claim that $M_Z$, defined in \Cref{lem:mmfg-yes-inst}, is a vertex cover of $H$. 
        For the sake of contradiction, assume that there is an edge $xy\in E(H)$ such that $xy$ is not covered by $M_Z$, \ie\ $x, y\notin M_Z$. 
        There are three following situations based on $x, y\in X\sqcup Y$ as follows:
        \begin{description}
            \item[Case-1:] When $x, y\in Y$.
            Let $x\in Y_i$ and $y\in Y_j$.
            Clearly, $x, y\notin Z$ as $x, y\notin M_Z$. 
            Let $v_p\in I_Z\cap V_i$ and $v_q\in I_Z\cap V_j$. 
            If $i\neq j$, we have complete bipartite graph with the partition $(V_i\setminus \{v_x\}, V_j\setminus \{v_y\})$ by \hyperref[step:4]{Step-4}.
            It implies that $v_pv_q\in E(\widehat{G})$ which is a contradiction.
            Moreover, if $i= j$ then we delete all but $\{v_x, v_y\}$ from $V_i$.
            Implying that $v_p, v_q\notin V(\widehat{G})$, a contradiction.
            \item[Case-2:] When $x\in X$ and $y\in Y$.
            Let $y\in Y_j$ for some $j\in [d]$.
            Since $x\notin M_Z$, it means that there is an edge $e\in Z\cap Q_x$, say $e\in Y_i$. 
            Moreover, $y\in Z$ as $y\notin M_Z$.
            If $i\neq j$, we have complete bipartite graph with the partition $(\{v_e, V_j\setminus \{v_y\}\})$ by \hyperref[step:5]{Step-5}. 
            If $v_q\in I_Z\cap V_j$, we have contradiction as $v_pv_q\in E(\widehat{G})$. 
            If $i= j$ then it must be that $e\neq y$. 
            Then, $v_e$ must be deleted in \hyperref[step:5]{Step-5}, \ie\ $v_e\notin V(\widehat{G})$.
            Hence, a contradiction.
            \item[Case-3:] When $x, y\in X$.
            Since $x, y\notin M_Z$, it must be that there exists two edges $e$ and $f$ such that $e\in Z\cap Q_x$ and $f\in Z\cap Q_y$.
            Clearly, $e\neq f$ as the one endpoint of $e$ and $f$ is in $D$. 
            We have $e\in Y_i$ and $f\in Y_j$ for some $i, j\in [d]$.
            By \hyperref[step:6]{Step-6} and \hyperref[step:11]{11}, we have $ef\in E(\widehat{G})$ which is a contradiction to the fact that $e, f\in Z$. 
        \end{description}
        The case analysis is mutually exclusive and exhaustive.
        We get a contradiction in each case.
        Therefore, $M_Z$ is a vertex cover of $H$.

        For backward ($\Leftarrow$) direction, let a matching $Z\subseteq Y$ in $G$ such that $M_Z$ is a vertex cover of $H$. 
        We claim that $I_Z$ is an independent set in $\widehat{G}_d$.
        Before proving it, we must prove that no vertex of $I_Z$ is deleted in the construction of the instance $(\widehat{G}, \ell, V_1, \dots, V_{\ell})$.
        The only steps involve with deletion of vertices are \hyperref[step:4]{Step-4} and \hyperref[step:4]{5}.
        Hence, only two situations.
        Consider an edge $yy'\in E(H)$ such that $y, y'\in Y_i$ for some $i\in [d]$.
        Since $M_Z$ is a vertex cover of $H$, it must be that at least one in $\{y, y'\}$ belong to $M_Z$.
        Moreover, the construction of $I_Z$ using $Z$ picks only exactly one vertex from each $V_i$. 
        Hence, it must be that either $v_y\in I_Z$ or $v_{y'}\in I_Z$.
        Therefore, $\{v_y, v_{y'}\}$ are not deleted in \hyperref[step:4]{Step-4}. 
        Now, consider an edge $xy\in E(H)$ such that $x\in X$ and $y\in Y_j$ for some $j\in [d]$. 
        Suppose that $v_e$ is deleted in \hyperref[step:5]{Step-5} where $e\in Q_x\cap Y_i$ for some $i\in [d]$ and $e\neq y$. 
        If $e\in Z$ then $x\notin M_Z$ as $e$ and $x$ shares an endpoint.
        Moreover, $y\notin Z\subseteq M_Z$ as $e, y\in Y_i$ and $Z$ is a matching in $G$. 
        Hence, no endpoint of edge $xy\in E(H)$ is in $M_Z$, which is contradiction to the fact that $M_Z$ is a vertex cover of $H$. 
        Therefore, no vertex in $I_Z$ is deleted in \hyperref[step:4]{Step-4} and \hyperref[step:4]{5}. 

        Now, we are ready to prove that $I_Z$ is an independent set in $\widehat{G}_d$. 
        For the sake of contradiction, assume that there are two vertices in $I_Z$ are adjacent in $\widehat{G}_d$. 
        Since $I_Z$ contains exactly one vertex from each partite set $V_i$, it must be that these two vertices belong to distinct partite sets. 
        We have the following cases with respect to the steps where the edge is introduced:
        \begin{description}
            \item[Case-1:] If the edge is introduced in \hyperref[step:3]{Step-3} then these two such two vertices are $v_y, v_{y'}\in I_Z$ with corresponding edges $y,y'\in Z$ in $G$.
            It must be that $y$ and $y'$ share an endpoint otherwise $v_yv_{y'}\notin E(\widehat{G})$.
            It contradicts the fact that $Z$ is a matching in $G$.
            \item[Case-2:] If the edge is introduced in \hyperref[step:4]{Step-4} then there is an edge $yy'\in E(H)$ such that $y\in Y_i$ and $y'\in Y_j$ for some $i, j\in [d]$.
            Here, $i\neq j$ and we have a complete bipartite graph with the partition $(V_i\setminus \{v_y\}, V_j\setminus \{v_{y'}\})$.
            Moreover, $v_yv_{y'}\in E(\widehat{G})$ according to our assumption, implying that neither $v_y$ nor $v_{y'}$ is in $I_Z$. 
            \ie\ $y, y'\notin Z$ which implies that the forcing edge $yy'\in E(H)$ is not covered by $M_Z$. 
            Hence, a contradiction.
            \item[Case-3:] If the edge is introduced in \hyperref[step:5]{Step-5} then there is an edge $xy\in E(H)$ such that $x\in X$ and $y\in Y_j$ for some $j\in [d]$. 
            Moreover, an edge $e\in Q_x\cap Y_i$ such that $i\neq j$ and two selected vertices are $v_e$ and some vertex in $V_j\setminus \{v_y\}$. 
            It implies that $x, y\notin M_Z$ as $v_e\in I_Z$ ($e\in Z$) and the selected vertex from $V_j$ is different from $v_y$.
            Hence, the edge $xy\in E(H)$ is not covered by $M_Z$ which is a contradiction.  
            \item[Case-4:] If the edge is introduced in \hyperref[step:6]{Step-6} then there is an edge $xx'\in E(H)$ such that $x, x'\in X$ and $v_e, v_f\in I_Z$ where $e\in Q_x$ and $f\in Q_{x'}$. 
            Hence, we have $e, f\in Z$ which is implying that $x, x'\notin M_Z$, which is a contradiction to the fact that $xx'$ is not covered by $M_Z$.
        \end{description}
        The case analysis is mutually exclusive and exhaustive.
        We get a contradiction in each case.
        Therefore, $I_Z$ is an independent set of $\widehat{G}_d$. 
        This completes the proof of claim.
    \end{claimproof}
    
    \begin{claim}
        \label{clm:matching-size-requirement}
        For each matching $Z\subseteq Y$ in $G$, $|M_Z| = |X|+|Z\cap \zeta_1|+|\{e\in \zeta_2\mid e\subseteq Z\}|$.
    \end{claim}
    \begin{claimproof}
        By the definition of the dissociation set $D$, it is clear that $X$ is a matching in $G$. 
        Note that each edge in $Y$ has at least one endpoint in $D$ and $V(X)\subseteq V(G)\setminus D$, \ie\ both endpoints of the edges in $X$ are in $V(G)\setminus D$.
        Implying that each edge in $Y$ can share endpoint with at most one edge in $X$.
        As $Z$ is a matching in $G$, hence, at most two edges of $Z$ can share an endpoint with an edge in $X$, \ie\ $|Z\cap Q_x|\le 2$ for each $x\in X$.
        By the definition of $M_Z$ in \Cref{lem:mmfg-yes-inst}, an edge in $X$ can not be in $M_Z$ if and only if $|Z\cap Q_x|\ge 1$, \ie
        \[
            |M_Z| = |Z| + |X| - |\{x\in X\mid |Z\cap Q_x|\ge 1\}| = |Z| + |X| - \sum\limits_{\substack{x\in X,\\
        |Z\cap Q_x|\ge 1}}1.
        \]
        By the definition of $\zeta_1$ in \hyperref[step:7]{Step-7}, it must be that $|Z| = |Z\cap \zeta_1| + \sum\limits_{x\in X}|Z\cap Q_x|$ as the edges in $\zeta_1$ do not share any endpoints with any edge in $X$. 
        After simplification, 
        \[
            |M_Z| = |X| + |Z\cap \zeta_1| + \sum\limits_{\substack{x\in X,\\
            |Z\cap Q_x|\ge 1}}\left(|Z\cap Q_x|-1\right)=|X| + |Z\cap \zeta_1| + |\{x\in X\mid |Z\cap Q_x|= 2\}|
        \]
        Clearly, $|\{x\in X\mid |Z\cap Q_x| = 2\}| = |\{e\in \zeta_2\mid e\subseteq Z\}|$.
        Therefore, $|M_Z| = |X|+|Z\cap \zeta_1|+|\{e\in \zeta_2\mid e\subseteq Z\}|$.
    \end{claimproof}
    
    \begin{claim}
        \label{clm:extra-partites}
        Let $Z\subseteq Y$ be a matching such that $M_Z$ is a vertex cover of $H$. 
        An independent set $\widehat{I_Z}$ of $\widehat{G}$ exists such that $|\widehat{I_Z}\cap V_i| = 1$ for all $i\in [d+\varepsilon]$ if and only if $|Z\cap \zeta_1|+|\{e\in \zeta_2\mid e\subseteq Z\}|\ge \varepsilon$.
    \end{claim}
    \begin{claimproof}
        For forward ($\Rightarrow$) direction, let $\widehat{I_Z}$ be an independent set of $\widehat{G}$ such that $|\widehat{I_Z}\cap V_i| = 1$ for all $i\in [d+\varepsilon]$. 
        Since $\widehat{I_Z}$ contains exactly one vertex from each $V_i$, there exist $e_j\in \zeta$ for each $j\in \{d+1, \dots, d+\varepsilon\}$ such that $\widehat{I_Z}\cap V_j= \{\mu_{e_j, j}\}$. 
        We claim that each such $e_j\in (\zeta_1\cap Z)\cup \{e\in \zeta_2\mid e\subseteq Z\}$. 
        Consider any index $j\in \{d+1, \dots, d+\varepsilon\}$ and let $y\in \zeta_1\cup (e\in \zeta_2)$. 
        WLOG, we assume that $y\in Y_i$ for some $i\in [d]$. 
        By \hyperref[step:9]{Step-9} and \hyperref[step:10]{10} of construction,  we have a complete bipartite graph with the partition $(\mu_{e_j, j}, V_i\setminus \{v_y\})$.
        Since $\widehat{I}_Z$ is an independent set containing $\mu_{e_j,j}$, and it contains only one vertex from each $V_i$, it must be that $v_y\in I_Z\cap V_i$. 
        It implies that $y\in Z$. 
        Therefore, our claim is true.

        Now, we have $\{\mu_{e_{d+1}, d+1}, \dots, \mu_{e_{d+\varepsilon}, d+\varepsilon}\}\subseteq \widehat{I_Z}$.
        We claim that $\{e_{d+1}, \dots, e_{d+\varepsilon}\}$ are distinct.
        For the sake of the contradiction, assume that two $e_i$ and $e_j$ are same for some $i, j\in \{d+1, \dots, d+\varepsilon\}$ such that $i\neq j$, say $e_i = e_j = e$.
        By \hyperref[step:8]{Step-8}, we have $\mu_{e, i}\mu_{e, j}\in E(\widehat{G})$. 
        However, $\mu_{e, i}, \mu_{e, j}\in \widehat{I_Z}$, which contradicts to the fact that $\widehat{I_Z}$ is an independent set of $\widehat{G}$.
        Hence, each selected vertex in each $V_i$ for $i\in \{d+1, \dots, d+\varepsilon\}$ corresponds to different $e\in \zeta_1\cup \zeta_2$. 
        It implies that $|Z\cap \zeta_1|+|\{e\in \zeta_2\mid e\subseteq Z\}|\ge \varepsilon$.

        For backward ($\Leftarrow$) direction, let $|Z\cap \zeta_1|+|\{e\in \zeta_2\mid e\subseteq Z\}|\ge \varepsilon$. 
        \ie\ there are pairwise distinct $\{e_{d+1}, \dots, e_{d+\varepsilon}\}\in (\zeta_1\cap Z)\cup \{e\in \zeta_2\mid e\subseteq Z\}$. 
        For each $j\in \{d+1, \dots, d+\varepsilon\}$, pick $\mu_{e_j, j}\in v_j$.
        Now, we evaluate $I_Z$ using \Cref{clm:correctness-d-partites} and define $\widehat{I_Z}= I_Z \cup \{\mu_{e_j, j}\mid j\in \{d+1, \dots, d+\varepsilon\}\}$. 
        Clearly, $\widehat{I_Z}$ contains exactly one vertex from each $V_i$ for $i\in [d+\varepsilon]$. 
        By \Cref{clm:correctness-d-partites}, we have $I_Z$ is an independent set in $\widehat{G}_d$. 
        Consider any $\mu_{e_j,j}\in \widehat{I_Z}$.
        Since $e_j\in (\zeta_1\cap Z)\cup \{e\in \zeta_2\mid e\subseteq Z\}$, it implies that there exists a $y\in Y_i$ for some $i\in [d]$ such that $y\in \{e_j\}\cup e_j$.
        We also have that $y\in Z$, hence $y\in V_i\cap I_Z$. 
        Moreover, we have a complete bipartite graph with partition $(\mu_{e_j,j}, V_i\setminus \{v_y\})$.
        Hence, no such vertex $\mu_{e_j,j}\in \widehat{I_Z}$ is adjacent to any vertex in $I_Z$ by \hyperref[step:9]{Step-9} and \hyperref[step:10]{10}. 
        It remains to check whether two $\mu_{e_i,i}, \mu_{e_j,j}\in \widehat{I_Z}$ are adjacent or not.
        For the sake of contradiction, assume that they are adjacent.
        Since $e_i\in \{e_{d+1}, \dots, e_{d+\varepsilon}\}$ are pairwise distinct and \hyperref[step:8]{Step-8} does not introduce any edge among them, hence they are also pairwise non-adjacent.
        Therefore, $\widehat{I_Z}$ is an independent set of $\widehat{G}$. 
        This completes the proof of claim.
    \end{claimproof}
    
    \begin{claim}
        \label{clm:final-correctness}
        $(G, H, k)$ is a \yesinst\ of \MMFG\ if and only if $(\widehat{G}, \ell, V_1, V_2, \dots, V_{\ell})$ is a \yesinst\ of \MIS.
    \end{claim}
    \begin{claimproof}
        For forward ($\Rightarrow$) direction, let $(G, H, k)$ be a \yesinst\ \ie there exists $M\subseteq E(G)$ such that $M$ is a matching in $G$ and a vertex cover of $H$.
        Let $D$ be a minimum dissociation set of $G$.
        Define $X = E(G-D)$ and $Y = E(G)\setminus X$.
        Define $Z = M\cap Y$.
        Using \Cref{clm:extra-partites}, we can evaluate a feasible solution $\widehat{I_Z}$ to the constructed instance $(\widehat{G}, \ell, V_1, \dots, V_{\ell})$. 
        Hence, the instance $(\widehat{G}, \ell, V_1, \dots, V_{\ell})$ is a \yesinst.

        For backward ($\Leftarrow$) direction, let the constructed instance $(\widehat{G}, \ell, V_1, \dots, V_{\ell})$ be a \yesinst\ \ie\ there exist a solution $\widehat{I_Z}$ to the instance $(\widehat{G}, \ell, V_1, \dots, V_{\ell})$. 
        By using \Cref{clm:extra-partites,clm:correctness-d-partites}, we get $Z\subseteq E(G)$ such that $Z$ is a matching and $M_Z$ is a vertex cover of $H$. 
        Hence, a feasible to $(G, H, k)$

        Therefore, it completes the proof of the claim.
    \end{claimproof}
    By the consequence of \Cref{obs:matching-bound-d}, $\varepsilon \le d$.
    Implying that the parameter $\ell$ of \MIS\ is at most $2d$, i.e., $\ell= \cOO(d)$.
    Clearly, Step-2 to Step-11 runs in $\poly(n)$ and Step-1 runs in $\cOO(1.713^d\poly(n))$~\cite{TSUR20191}.
    Hence, the complete construction procedure runs in $\cOO(1.713^d\poly(n))$ and the parameter $\ell$ of \MIS\ is $\cOO(d)$, i.e., $\cOO(\diss(G))$. 
    Therefore, it is a parameterized reduction \ie\ $\MMFG\in W[1]$ when parameterized by the dissociation number $\diss(G)$ of the primary graph.
\end{proof}
By the consequence of \Cref{thm:w1-diss-G,w-hard-diss-G}, we have the following crucial result.
{\MmfgDissGWComplete*}

\section{Fixed-Parameter Tractability Results}

\begin{lemma}
    \label{lem:decide-by-vc}
    Let $(G, H, w, k)$ be an instance of \wmmfg\ and $S$ be a vertex cover of the forcing graph $H$. 
    There exists an algorithm to decide \WMMFG\ in $\cOO^*(2^{|S|})$ time. 
\end{lemma}
\begin{proof}
    We first provide the algorithm that decides an instance of \WMMFG\ $(G, H, w, k)$ given a vertex cover $S$ of the forcing graph $H$.
    Here, $G$, $k$ and $w$ is the primary graph, the solution size and the weight function $w:E(G)\to \mathbb{Q}_{\ge 1}$.
    \vspace{-8pt}
    \subparagraph*{Algorithm.}
    The algorithm completes in the following steps:
    \begin{itemize}
        \item If $S$ is a matching in $G$ and $w(S)\ge k$ then we return \yesinst\ otherwise we proceed with the following steps.
        \item For every subset $X \subseteq S$:
        \begin{itemize}
            \item Let $Y = S \setminus X$.
            \item If $H[Y]$ contains an edge, skip this $X$.
            \item Define the set $C = X \cup \left( N_H(Y) \setminus S \right).$
            \item If $C$ is not a matching in $G$, skip this $X$.
            Let $V(C)$ be the set of vertices of $G$ incident to the edges in $C$.
            \item Compute a matching $M'$ with maximum possible weight in the graph $G - V(C)$ using {\em Edmonds' Blossom Algorithm~\cite{edmonds_paths_1965}} with respect to the given weight function $w:E(G)\to \mathbb{Q}_{\ge 1}$.
            \item Let $M = C \cup M'$. If $w(M) \ge k$, output \yesinst\ and halt.
        \end{itemize}
        \item If no subset $X$ of $S$ yields $w(M) \ge k$, output \noinst.
    \end{itemize}
    We prove that the above algorithm decides \WMMFG\ correctly and runs in time $\cOO^*(2^{|S|})$. 
    \begin{claim}\label{claim:char}
        Let $S$ be a vertex cover of the forcing graph $H$, and let $I = V(H) \setminus S$.
        For any subset $X \subseteq S$, define $Y = S \setminus X$ and $C = X \cup \left( N_H(Y) \setminus S \right)$.
        Then,
        \begin{enumerate}
            \item If $H[Y]$ has no edges, then $C$ is a vertex cover of $H$.
            \item If $C'$ is any vertex cover of $H$, then for $X = C' \cap S$ and $Y = S \setminus X$, we have $H[Y]$ edgeless and $C \subseteq C'$.
        \end{enumerate}
    \end{claim}
    \begin{claimproof}
        For (1), assume $H[Y]$ is edgeless.
        Take any edge $uv \in E(H)$; WLOG, let $u \in S$ as $S$ is a vertex cover.
        If $u \in X$, it is covered.
        Otherwise, $u \in Y$.
        If $v \in S$, then $v \notin Y$ (else $uv \in H[Y]$), so $v \in X$.
        If $v \in I$, then $v \in N_H(Y) \setminus S \subseteq C$.
        Thus, every edge is covered, so $C$ is a vertex cover.

        For (2), let $C'$ be a vertex cover, $X = C' \cap S$, $Y = S \setminus X$.
        If $H[Y]$ had an edge, it would be disjoint from $C'$, contradiction; hence $H[Y]$ is edgeless.
        For any $y \in Y$ and $v \in N_H(y) \setminus S$, edge $yv$ is covered by $C'$.
        Since $y \notin C'$, we get $v \in C'$.
        Thus, $N_H(Y) \setminus S \subseteq C'$, and together with $X \subseteq C'$, this gives $C \subseteq C'$.
    \end{claimproof}
    \begin{claim}\label{claim:solution_contains}
        If $(G, H, w, k)$ is a \yesinst, then there exists a subset $X \subseteq S$ such that the set $C$ constructed in the algorithm satisfies:
        \begin{enumerate}
            \item $C$ is a vertex cover of $H$,
            \item $C$ is a matching in $G$, and
            \item $C \subseteq M$ for some solution matching $M$.
        \end{enumerate}
    \end{claim}
    \begin{claimproof}
        Let $\widehat{M}$ be a solution to the instance $(G, H, w, k)$.
        Define $X = \widehat{M} \cap S$ and $Y = S \setminus X$.
        By \Cref{claim:char}, $H[Y]$ is edgeless and, for the corresponding set $C = X \cup (N_H(Y) \setminus S)$, we have $C \subseteq \widehat{M}$.
        As $\widehat{M}$ is a matching, every subset of $\widehat{M}$ is also a matching; hence $C$ is a matching in $G$.
        \Cref{claim:char} also ensures that $C$ is a vertex cover of $H$.
    \end{claimproof} 
    \vspace{-8pt}
    \subparagraph*{Correctness}
    ($\Rightarrow$) Assume that the algorithm outputs \yesinst.
    Then, for some $X \subseteq S$, it constructs $C$ and a maximum weighted matching $M'$ in $G - V(C)$, and sets $M = C \cup M'$ with $w(M) \ge k$.
    By \Cref{claim:solution_contains}, $C$ is a vertex cover of $H$; hence $M \supseteq C$ is also a vertex cover.
    Also, $C$ is a matching by construction, and $M'$ is a matching in $G - V(C)$, so their vertex sets are disjoint in $G$.
    Therefore, $M$ is a matching in $G$.
    Thus, $M$ is a valid solution.
    
    ($\Leftarrow$) Suppose that $(G, H, w, k)$ is a \yesinst, and let $\widehat{M}$ be a solution, i.e., a matching in $G$, a vertex cover of $H$, and $w(\widehat{M}) \ge k$.
    Define $X = \widehat{M} \cap S$ and $Y = S \setminus X$.
    Since $\widehat{M}$ is a vertex cover of $H$, the set $Y$ can not contain any edge of $H$; otherwise, that edge would have both endpoints outside $\widehat{M}$, contradicting the vertex cover property.
    Hence, $H[Y]$ is edgeless.
    By \Cref{claim:char}, the set $C= X \cup \left(N_{H}(Y)\setminus S\right)$ is a vertex cover of $H$.
    Moreover, for any $y\in Y$ and $v\in N_{H}(y)\setminus S$, the edge $yv$ must be covered by $\widehat{M}$; since $y\notin \widehat{M}$, we must have $v\in \widehat{M}$.
    Together with $X\subseteq \widehat{M}$, this implies $C\subseteq \widehat{M}$.
    It implies that $C$ is a matching of $G$ as every subset of a matching is also a matching.
    Therefore, when the algorithm enumerates this specific subset $X\subseteq S$, it will not skip it: $H[Y]$ and $C$ is a matching.
    The algorithm then computes a maximum weighted matching $M'$ in $G'= G - V(C)$.
    Since $\widehat{M} \setminus C$ is a matching in $G'$, its total weight is at most the weight of a maximum weight matching in $G'$, i.e.,
    \[
    w(M') \ge w(\widehat{M} \setminus C) = w(\widehat{M}) - w(C).
    \]
    Therefore, the algorithm constructs $M = C \cup M'$ with
    \[
    w(M) = w(C) + w(M') \ge w(C) + (w(\widehat{M}) - w(C)) = w(\widehat{M}) \ge k.
    \]
    Hence, the algorithm outputs \yesinst.
    \vspace{-8pt}
    \subparagraph*{Running Time.}
    Now, we analyze the running time of the FPT algorithm.
    The algorithm may enumerate all $2^{|S|}$ subsets $X \subseteq S$.
    For each such subset $X$, it checks whether $H[Y]$ is edgeless in $\cOO(|E(H)|)$ time, constructs $C$, and verifies that $C$ is a matching in $G$ in polynomial time in $|V(G)|$ and $|E(G)|$; finally, it computes a maximum matching $M'$ in $G - V(C)$ in polynomial time using Edmonds' blossom algorithm~\cite{edmonds_paths_1965} (or the Hopcroft--Karp algorithm~\cite{HopcroftK73} if $G$ is bipartite).
    Hence, the total running time is $\cOO\left(2^{|S|}\poly(n)\right)= \cOO^*\left(2^{|S|}\right)$.

    This completes the proof of the lemma. 
\end{proof}

{\WMmfgFPTk*}
\begin{proof}
    Let $(G, H, w, k)$ be an instance of \WMMFG\ where $G$, $H$, $k$, and $w$ is the primary graph, forcing graph, the weight of the solution size and a weight function $w:E(G)\to\mathbb{Q}_{\ge 1}$.
    We first provide a sketch of the algorithm as follows:
    \vspace{-8pt}
    \subparagraph*{Algorithm.}
    The algorithm completes in two important steps.
    We first find construct a 2-\sat\ formula $\varphi$ of the instance $(G, H, w, k)$ as defined in \Cref{lem:sat-to-matching}. 
    \begin{itemize}
        \item If $\varphi$ is unsatisfiable, return \noinst.
        \item Otherwise, we evaluate a feasible matching $M$ using \Cref{clm:sat-to-matching}.
        \item If $\sum\limits_{e\in M}w(e)\ge k$, return \yesinst.
        \item If $\sum\limits_{e\in M}w(e)<k$, then we invoke \Cref{lem:decide-by-vc} for vertex cover $M$ of the forcing graph.
        \item If \Cref{lem:decide-by-vc} outputs a \yesinst\ then we return \yesinst\ Otherwise we return \noinst.
    \end{itemize}
    This completes the description of the algorithm.
    The correctness of the algorithm follow from the correctness of \Cref{lem:decide-by-vc,lem:sat-to-matching}.
    \vspace{-8pt}
    \subparagraph*{Running Time.}
    The 2-\sat\ formula $\varphi$ corresponding to the instance $(G, H, w, k)$ has $m$ boolean variables and $\cOO(m^2+\widehat{m})$ clauses where $\widehat{m}= |E(H)|$.
    $\varphi$ can be constructed and solved in $\poly(n)$ time.
    If the algorithm does not return after solving 2-\sat\ formula $\varphi$ and checking the condition $|M|\ge k$ then it must be that $|M|<k$.
    Now, we invoke \Cref{lem:decide-by-vc} that runs in $\cOO(2^{|M|})\poly(n)$.
    Hence, the total running time of the algorithm is $\cOO^*(2^k)$.

    This completes the proof of the theorem. 
\end{proof}

{\WMmfgFPTVC*}
Note that the vertex cover number ${\vc}$ is the size of a vertex cover with the smallest cardinality, not the minimum weighted vertex cover.
\begin{proof}
    Let $(G, H, w, k)$ be an instance of \wmmfg, where $V(H) = E(G)$, and let $p = {\vc}(H)$.
    The steps of the FPT algorithm for \wmmfg\ are as follows:
    \begin{itemize}
        \item Compute a vertex cover $S$ of the forcing graph $H$ with the smallest cardinality, say $p= {\vc}(H) = |S|$, and its size $p$ using standard FPT branching algorithm for \VC\ in $2^{p}\poly(n)$.
        \item Now, we invoke \Cref{lem:decide-by-vc} for vertex cover $S$ of the forcing graph. 
    \end{itemize}
    The Correctness of the algorithm follow from \Cref{lem:decide-by-vc} directly.
    \vspace{-8pt}
    \subparagraph*{Running Time.}
    Now, we analyze the running time of the FPT algorithm. Computing a minimum vertex cover $S$ of $H$ of size $p$ takes $2^p\poly(|V(H)|)$ time using the standard branching algorithm for \VC~\cite{cygan2015parameterized}.
    The invoked \Cref{lem:decide-by-vc} takes $\cOO^*(2^{p})$ time. 
    Hence, the total running time is $\cOO^*\left(2^{{\vc}(H)}\right)$.

    \noindent Therefore, \wmmfg\ is fixed-parameter tractable with respect to the vertex cover number of the forcing graph $H$ as a parameter.
\end{proof}

\section{A Polynomial Kernel For \WMMFG}
In this section, we provide a polynomial kernel for \wmmfg\ when parameterized by the solution size $k$.
By the consequence of~\Cref{lem:sat-to-matching}, we are able to compute a feasible matching of a \WMMFG\ instance in polynomial time which motivates our very \Cref{rrule:sat-to-matching}.
We apply the reduction rules exhaustively in their order of representation.
Hence, we assume that none of the preceding reduction rule is applicable before applying any reduction rule.
\begin{lemma}
    \label{rrule:sat-to-matching}
    Let $(G, H, w, k)$ be an instance of \WMMFG\ and $\varphi$ be the corresponding 2-\sat\ formula of $(G, H, w, k)$ as defined in~\Cref{lem:sat-to-matching}.
    If no satisfiable assignment exists for $\varphi$ exists then $(G, H, w, k)$ is a \noinst.
    Otherwise, let $M$ be corresponding feasible solution to a satisfiable assignment of $\varphi$. 
    If $w(M)\ge k$ then $(G, H, w, k)$ is a \yesinst.
\end{lemma}
The safeness of~\Cref{rrule:sat-to-matching} follows from the correctness of~\Cref{lem:sat-to-matching}. 
After exhaustive application of~\Cref{rrule:sat-to-matching}, we have a matching $M\subseteq E(G)$ of the weight at most $k-1$ such that $M$ is a vertex cover of $H$, \ie\ $w(M)\le k-1$. 
It implies that $|M|\le w(M)\le k-1$

\begin{lemma}
    \label{lem:max-matching-bound}
    Let $(G, H, w, k)$ be an instance of \WMMFG\ and \Cref{rrule:sat-to-matching} is not applicable.
    Let $X\subseteq E(G)$ be a maximum cardinality matching of $G$. 
    If $|X|\ge 2k-1$ then $(G, H, k)$ is a \yesinst.
\end{lemma}
\begin{proof}
    Since \Cref{rrule:sat-to-matching} is not applicable to the instance $(G, H, w, k)$, it implies that there is a matching $M\subseteq E(G)$ with $|M|\le k-1$ such that $M$ is a vertex cover in $H$. 
    Define $X'= \{e\in X\mid e\cap V(M)=\emptyset\}$. 
    Clearly, $X'\subseteq X$ and $M\cup X'\subseteq E(G)$ is matching in $G$ that is a vertex cover of $H$.
    Moreover, at most $2|M|$ edges are deleted from $X$ to obtain $X'$ as $X$ is a matching and $M$ matches exactly $2|M|$ vertices in $G$, \ie\ $|X'|\ge |X|-2|M|$. 
    Since $M$ and $X'$ are disjoint sets by the definition of $X'$, $|M\cup X'| = |M|+|X'|\ge |X|-|M|\ge k$. 
    Observe that $w(M\cup X')\ge |M\cup X'|.$
    Hence, $M\cup X'$ is matching of the weight at least $k$ in $G$ and a vertex cover of $H$. 
    Therefore, $(G, H, w, k)$ is a \yesinst.
\end{proof}
By the consequence of \Cref{lem:max-matching-bound}, the cardinality of any maximum matching $X$ is at most $2(k-1)$.

\subparagraph*{Reducing The Forcing Graph.}
As $M$ is a vertex cover of $H$, it implies that each edge in $H$ is incident to at least one vertex in $M$. 
We perform the following operation for each $e\in M$ to obtain the reduced forcing graph:
\begin{itemize}
    \item If $d_H(e)\le 2k-1$, we retain all the forcing edges incident to $e$;
    \item If $d_H(e)>2k-1$, we retain any $2k-1$ distinct forcing edges incident to $e$. 
\end{itemize}
We delete rest of the edges of the forcing graph $H$ and say the reduced forcing graph $\widehat{H}$. 
Since $|M|\le k-1$, $|E(\widehat{H})|\le (2k-1)|M|$, \ie\ $|E(\widehat{H})|\le (2k-1)(k-1) = \cOO(k^2)$. 

\begin{claim}
    \label{clm:vertex-cover-preserved}
    For every matching $M'\subseteq E(G)$, $M'$ is a vertex cover of $H$ if and only if $M'$ is a vertex cover of $\widehat{H}$.  
\end{claim}
\begin{claimproof}
    For the forward $(\Rightarrow)$ direction, it is trivially true as $E(\widehat{H})\subseteq E(H)$. 

    For the backward $(\Leftarrow)$ direction, let $M'$ be a matching in $G$ such that $M'$ is a vertex cover of $\widehat{H}$. 
    Since $X$ is a maximum matching of $G$ of size at most $2(k-1)$ after the application of \Cref{lem:max-matching-bound}, $|M'|\le |X|\le 2(k-1)$. 
    Let us pick an arbitrary vertex $e\in M$ such that $d_H(e)>2k-1$. 
    By the construction of $\widehat{H}$, $d_{\widehat{H}}(e)\le 2k-1$. 
    If $e\notin M'$ and $M'$ covers each edge in $\widehat{H}$, it implies that each $2k-1$ edges incident to $e$ must be in $M'$. 
    Implying that $|M'|\ge 2k-1$ which is a contradiction to the fact that $|X|\le 2(k-1)$. 
    Hence, each $e\in M'$ for each $e\in M$ such that $d_H(e)>2k-1$. 

    Now, consider any arbitrary edge $ef\in E(H)$. 
    If $d_H(e)\le 2k-1$ then it must be that $ef\in E(\widehat{H})$.
    So, it is covered by $M'$. 
    If $d_H(e)>2k-1$ then it must also be that $e\in M'$ as discussed earlier.
    Therefore, $M'$ is a vertex cover of $H$. 
    It completes the proof of the claim.
\end{claimproof}
\subparagraph*{Reducing The Primary Graph.}
Since every maximum matching $X$ is a maximal matching, it must be that $V(X)$ is a vertex cover of $G$.
Hence, $I := V(G)\setminus V(X)$ is an independent set of $G$. 
Let $E(G)_{>0} = \{e\in E(G)\mid d_{\widehat{H}}(e)>0\}$. 
We construct a reduced primary graph $\widehat{G}$ by applying the following operations:
\begin{itemize}
    \item We retain each edge in $G$ of non-zero degree in the reduced forcing graph $\widehat{H}$, \ie\ $E(G)_{>0}\subseteq E(\widehat{G})$.
    Since each forcing edge in $H$ has exactly two endpoints and each endpoint of a forcing edge corresponds to an edge in $G$, $|E(G)_{>0}|\le 2|E(\widehat{H})|\le 2(2k-1)(k-1)$. 
    \item We retain each edge such that both endpoints are in $V(X)$.
    It means that the number of possible such retained edges are $\binom{|V(X)|}{2}$, \ie\ $\binom{4(k-1)}{2}$.
    \item For each $u\in V(X)$, define a set $E_u = \{uv\in E(G)\setminus E(G)_{>0} \mid v\in I\}$. 
    If $|E_u|\le 2(k-1)$, we retain all the edges otherwise we retain $(2k-1)$ edges with maximum weights in $E_u$. 
    Hence, the number of such retained edges are at most $2(k-1)|V(X)|$, \ie\ $8(k-1)^2$. 
    \item Now, we delete all the rest of the edges in $G$ that is not retained by previous operations and the isolated vertices.
\end{itemize}
Finally, we update the reduced graph $\widehat{H'} = (E(\widehat{G}), E(\widehat{H}))$. 
Hence, \[
|E(\widehat{G})| = |V(\widehat{H'})|\le 2(2k-1)(k-1)+\binom{4(k-1)}{2}+8(k-1)^2 = \cOO(k^2). 
\]
Moreover, $|E(\widehat{H'})| = |E(\widehat{H})| = \cOO(k^2)$ and $|V(\widehat{G})|\le 2|E(\widehat{G})| = \cOO(k^2)$. 
Therefore, the size of reduced instance is $|V(\widehat{G})| + |E(\widehat{G})| + |V(\widehat{H'})| + |E(\widehat{H'})|$, \ie\ $\cOO(k^2)$. 
Now, we prove a crucial claim which shows that the retained primary graph preserves the existence of a feasible matching.
\begin{claim}
    \label{clm:matching-preserved}
    For each matching $\widehat{M}$ in $G$, there exists a matching $\widehat{M'}$ in $\widehat{G}$ such that $|\widehat{M}|=|\widehat{M'}|$ and $w(\widehat{M'})\ge w(\widehat{M})$.
    Moreover, If $\widehat{M}$ is a vertex cover of $\widehat{H}$, $\widehat{M'}$ is also a vertex cover of $\widehat{H}$. 
\end{claim}
\begin{claimproof}
    Let $\widehat{M}$ be an arbitrary matching in $G$.
    Clearly, $|\widehat{M}|\le |X|\le 2(k-1)$. 
    Note that if $\widehat{M}\subseteq E(\widehat{G})$ then the claim is trivially true by taking $\widehat{M'} = \widehat{M}$.
    Hence, let us consider that there is an edge $uv\in \widehat{M}\setminus E(\widehat{G})$. 
    It implies that $uv$ must be deleted in construction of the reduced primary graph $\widehat{G}$. 
    Since $uv$ was deleted, it must be that it can neither be in $E(G)_{>0}$ nor its both endpoints are in $V(X)$. 
    Moreover, $V(X)$ is a vertex cover of $G$ and $I$ is an independent set of $G$.
    Implying that $u\in V(X)$, $v\in I$, $uv\notin E(G)_{>0}$, and $uv\in E_u$. 
    Hence, there must be $2(k-1)$ distinct edges in $E_u\setminus \{uv\}$ which are retained in $\widehat{G}$, say $uv_{1}, uv_2, \dots, uv_{2(k-1)}$ are the retained edges, where $v_i\in I$ for each $i\in [2(k-1)]$. 
    Now, $|\widehat{M}\setminus \{uv\}| = |\widehat{M}|-1\le 2k-3$.
    It means that each edge in $\widehat{M}\setminus \{uv\}$ can cover at most one vertex of $I$ as $I$ is an independent set. 
    Hence, there is a vertex $v_i\in I$ which is not covered by $\widehat{M}\setminus \{uv\}$. 
    Define $\widehat{M'} = (\widehat{M}\setminus \{uv\})\cup \{uv_i\}$.
    Clearly, $\widehat{M'}$ is a matching as $v_i$ is not covered by $\widehat{M}\setminus \{uv\}$ and $uv$ is replaced by $uv_i$. 
    Moreover, for each such $uv\in \widehat{M}\setminus E(\widehat{G})$, we do the same.
    Therefore, it is trivial now that $|\widehat{M'}|=|\widehat{M}|$. 
    Since we retain the edges with maximum weights, it must be that $w(uv_i)\ge w(uv)$ for each $i\in [2(k-1)]$.
    Therefore, $w(\widehat{M'})\ge w(\widehat{M})$. 
    
    As we discussed earlier, that $uv, uv_i\notin E(G)_{>0}$, \ie\ $d_{\widehat{H}}(uv) = d_{\widehat{H}}(uv_i)=0$. 
    Hence, Replacing the edge $uv$ with $uv_i$ does not uncover any edge in $\widehat{H}$. 
    Therefore, if $\widehat{M}$ is a vertex cover of $\widehat{H}$ then $\widehat{M'}$ is a vertex cover of $\widehat{H}$ as well.

    This completes of the proof of the claim.
\end{claimproof}
Now, we are ready to prove the correctness of the reduction.
\begin{claim}
    \label{clm:correctness-reduction}
    $(G, H, w, k)$ is a \yesinst\ if and only if $(\widehat{G}, \widehat{H'}, w, k)$ is a \yesinst.
\end{claim}
\begin{claimproof}
    For the forward $(\Rightarrow)$ direction, let $(G, H, w, k)$ be a \yesinst.
    It implies that there exists a matching $M$ in $G$ of the weight at least $k$ such that $M$ is a vertex cover of $H$. 
    By \Cref{clm:matching-preserved}, there exists a matching $M'$ in $\widehat{G}$ such that $w(M')\ge w(M)\ge k$.
    As $E(\widehat{H})= E(\widehat{H'})$ and by \Cref{clm:vertex-cover-preserved,clm:matching-preserved}, $M'$ is also a vertex cover of $\widehat{H'}$. 
    Hence, $(\widehat{G}, \widehat{H'}, w, k)$ is a \yesinst.

    For the backward $(\Leftarrow)$ direction, let $(\widehat{G}, \widehat{H'}, w, k)$ is a \yesinst.
    It implies that there exists a matching $\widehat{M}$ in $\widehat{G}$ of the weight at least $k$ such that $\widehat{M}$ is a vertex cover of $\widehat{H'}$. 
    Since the reduced primary graph $\widehat{G}$ is a subgraph of the graph $G$, $\widehat{M}$ is also a matching in $G$. 
    Again, by \Cref{clm:vertex-cover-preserved}, $\widehat{M}$ also covers $H$. 
    Therefore, $(G, H, k)$ is also a \yesinst.

    It completes the proof of the claim.
\end{claimproof}
\subparagraph*{Bounding The Encoding Size of $(\widehat{G}, \widehat{H'}, w, k)$.}
Note that the number of edges and vertices in the reduced instance $(\widehat{G}, \widehat{H'}, w, k)$ are bounded by $\cOO(k^2)$.
However, the encoding length of the weight of edges may not be bounded by the solution size $k$, the parameter, as the weight on the edges are nonnegative rational numbers.
To obtain a polynomial kernel with respect to $k$, we apply the {\em weight compression theorem} of Frank and Tardos~\cite{FrankT87} (see also~\cite{EtscheidKMR17}) defined in~\Cref{prop:frank-tardos}.
Let $E(\widehat{G})=\{e_1, \dots, e_{\ell}\}$, where $\ell = \cOO(k^2)$.
Clearly, $\mathbf{q}=(w(e_1), \dots, w(e_{\ell}), k)\in \mathbb{Q}_{\ge 1}^{\ell+1}\subseteq \mathbb{Q}^{\ell +1}$.
After the application of~\Cref{prop:frank-tardos} with $r = \ell+1$ and $N=2k$, we get a new vector $\overline{\mathbf{q}}= (\overline{w}(e_1),\dots, \overline{w}(e_{\ell}), \overline{k})\in \mathbb{Z}^{\ell +1}$ in polynomial time.
By \Cref{prop:bounding-vector-size}, the encoding length of each entry of the vector $\overline{\mathbf{q}}$ is bounded by $\cOO(r^3+r^2\log{N})$, \ie\ $\cOO(k^6)$.
Since $\overline{\mathbf{q}}$ consists of $\ell+1=\cOO(k^2)$ entries, its total encoding length is bounded by $\cOO(k^8)$.
Moreover, the graphs $\widehat{G}$ and $\widehat{H'}$ can be encoded using $\cOO(k^2)$ bits.
Hence, the total encoding length of the reduced instance $(\widehat{G},\widehat{H'},\overline{w},\overline{k})$ is $\cOO(k^8)$.
To prove the correctness of the reduction, we show the following claim.
\begin{claim}
    $(\widehat{G}, \widehat{H'}, w, k)$ is a \yesinst\ if and only if $(\widehat{G}, \widehat{H'}, \overline{w}, \overline{k})$ is a \yesinst.
\end{claim}
\begin{claimproof}
    We first prove that $(\widehat{G}, \widehat{H'}, \overline{w}, \overline{k})$ is a valid instance of \WMMFG.
    Let $\mathbf{u}_i\in \mathbb{Z}^{\ell+1}$ be the $i$-th unit vector, \ie\ $\|\mathbf{u}_i\|_1=1\le N-1$. 
    By~\Cref{prop:frank-tardos}, $\operatorname{sign}(\mathbf{q}^{\top}\mathbf{u}_i)=\operatorname{sign}(\overline{\mathbf{q}}^{\top}\mathbf{u}_i).$
    Moreover, $\overline{w}(e_i)\ge 1$ for each $i\in [\ell]$ and $\overline{k}\ge 1$ as $w(e_i)\ge 1$ for each $i\in [\ell]$ and $k\ge 1$.
    Hence, $(\widehat{G}, \widehat{H'}, \overline{w}, \overline{k})$ is a valid instance of \WMMFG.

    For the forward $(\Rightarrow)$ direction, let $(\widehat{G}, \widehat{H'}, w, k)$ is a \yesinst\ implying that there exists a matching $\widehat{M}$ in $\widehat{G}$ with $w(\widehat{M})\ge k$ such that $\widehat{M}$ is a vertex cover of $\widehat{H'}$. 
    Define a vector $\mathbf{b}_{\widehat{M}} = (\chi_{\widehat{M}}, -1)\in \mathbb{Z}^{\ell+1}$ where $\chi_{\widehat{M}}\in \{0,1\}^{\ell}$ is the characteristic vector of $\widehat{M}$.
    Now, $\|\mathbf{b}_{\widehat{M}}\|_1=|\widehat{M}|+1\le 2(k-1)+1=2k-1 = N-1$, as the cardinality of any maximum matching in $\widehat{G}$ is at most $2(k-1)$.
    By \Cref{prop:frank-tardos} we have $\operatorname{sign}(\overline{w}(\widehat{M})-\overline{k})= \operatorname{sign}(\overline{\mathbf{q}}^{\top}\mathbf{b}_{\widehat{M}})= \operatorname{sign}(\mathbf{q}^{\top}\mathbf{b}_{\widehat{M}})= \operatorname{sign}(w(\widehat{M})-k).$
    Since $\widehat{M}\ge k$, $\overline{w}(\widehat{M})\ge \overline{k}$. 
    No modification is done in $\widehat{G}$ and $\widehat{H'}$, implying that $\widehat{M}$ is matching in $\widehat{G}$ and a vertex cover of $\widehat{H'}$. 
    Hence, $(\widehat{G}, \widehat{H'}, \overline{w}, \overline{k})$ is a \yesinst.

    For the backward $(\Leftarrow)$ direction, the argument is symmetric to the forward $(\Rightarrow)$ direction proof as $\operatorname{sign}(\overline{\mathbf{q}}^{\top}\mathbf{b}_{\widehat{M}})= \operatorname{sign}(\mathbf{q}^{\top}\mathbf{b}_{\widehat{M}})$. 
    It completes the proof of the claim.
\end{claimproof}
Therefore, we have the following result.
{\MmfgPolyK*}

\begin{tcolorbox}[title = AI Disclosure, colback=white, colframe=black]
  All the results are the contributions of the authors.
  ChatGPT Astra 6.2 was used to search for few additional notations such as $\zeta$, $\tau$ etc. in the construction procedure of~\Cref{thm:w1-diss-G} in order to write properly.
  However, the author did not scaffold the ideas to any AI tool and have written it fully themselves.
\end{tcolorbox}

\bibliography{ref.bib}

\end{document}